\documentclass[sigconf,nonacm]{acmart}

\usepackage{graphicx} % Required for inserting images
\usepackage{tabularx}
\usepackage{booktabs}
\usepackage{tcolorbox}
\usepackage{xcolor}
\usepackage{float}

\title[How AI Workflow Configuration Shapes Experiences and Outcomes in Workplace Tasks]{No AI, AI Before, AI After, or AI Throughout? How AI Workflow Configuration Shapes Experiences and Outcomes in Workplace Tasks}

\date{June 2026}

\begin{document}

% use anonymous verison for now
\author{Annya Dahmani}
\authornotemark[2]
\email{adahmani@berkeley.edu}
%\correspondingauthor
%\authornotemark[1]
\affiliation{%
  \institution{University of California, Berkeley}
  \city{Berkeley}
  \state{California}
  \country{United States}}

\author{Markelle Roesti}
\authornotemark[2]
\email{markelleroesti@gmail.com}
\affiliation{%
  \institution{Independent Researcher}
  \city{Boulder}
  \state{Colorado}
  \country{United States}}

\author{Renata Barreto}
\email{rbarretom@ebay.com}
\affiliation{%
  \department{Responsible AI}
  \institution{eBay}
  \city{San Jose}
  \state{California}
  \country{United States}}

\author{Mohammad Tahaei}
\email{mtahaei@ebay.com}
\affiliation{%
  \institution{eBay}
  \city{San Jose}
  \state{California}
  \country{United States}}

\renewcommand{\shortauthors}{Dahmani et al.}
\makeatletter
\g@addto@macro\@authornotes{\footnotetext[2]{This work was conducted while the author was affiliated with eBay.}}
\makeatother

\newcommand{\ad}[1]{\textcolor{blue}{[AD: #1]}}
\newcommand{\mr}[1]{\textcolor{orange}{[MR: #1]}}
\newcommand{\mt}[1]{\textcolor{red}{[MT: #1]}}
\newcommand{\rb}[1]{\textcolor{green}{[RB: #1]}}

\begin{abstract}
AI is increasingly integrated into knowledge work, yet little is known about how the timing of AI assistance shapes workers' experiences and task outcomes. Surveying 251 enterprise workers, we reveal a belief-behavior tension: while 65\% believe independent ideation before using AI yields better results, 81\% still use AI continuously. To understand this, we conducted a randomized experiment with 103 workers comparing four workflows (No AI, AI Before, AI After, AI Throughout) across three common enterprise tasks derived directly from their reported daily workflows. While continuous AI access reduced perceived difficulty and improved evaluator-rated quality, it diminished self-reported cognitive engagement, reduced psychological ownership, and homogenized final outputs. These findings expose a tradeoff between immediate output quality and deeper worker engagement. We conclude that AI access timing should evolve from a generic default into a deliberate, multi-level design choice, allowing developers and organizations to balance immediate task execution with long-term workforce capabilities.
\end{abstract}



\begin{teaserfigure}
  \centering
  \includegraphics[width=\textwidth]{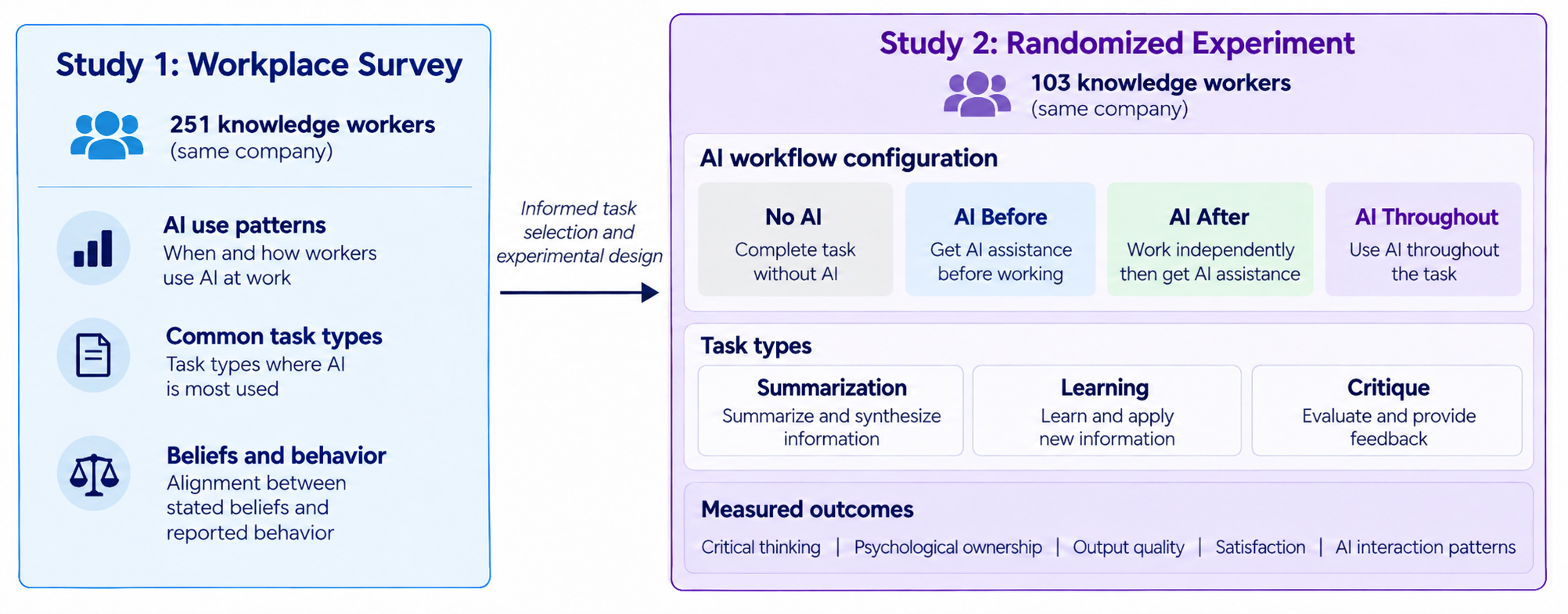}
  \caption{Overview of the study design. Findings from the Study 1 survey informed the AI timing conditions and workplace tasks used in the Study 2 experiment.}
  \label{fig:method}
\end{teaserfigure}

\maketitle

\section{Introduction}

AI is becoming a routine component of knowledge work. In a 2026 Gallup survey, 52\% of U.S. employees reported using AI in their role, including 30\% who used it a few times per week or more \cite{gallup2026}. Yet little is known about how workers actually sequence AI assistance and independent effort within their everyday work: a worker may consult AI before developing an initial perspective, only after producing a first attempt, or continuously while developing, evaluating, and refining their work. These workflow configurations assign different roles to the worker and the AI and may therefore shape not only what is produced, but also how workers engage with, evaluate, and experience their work. 
This raises two related human--computer interaction questions: \textit{how do workers sequence AI assistance and independent effort in practice, and what tradeoffs follow from different workflow configurations?}

Prior research demonstrates that AI assistance can improve immediate performance across professional writing, software development, and consulting tasks \cite{Noy2023ExperimentalEvidence,Cui2026Effects,DellAcqua2026Jagged}. However, these immediate benefits can coexist with less favorable outcomes beyond assisted task completion. Experimental studies have found that AI assistance can impair subsequent unassisted performance \cite{Shen2026AISkill}, reduce persistence on later independent tasks \cite{Liu2026AIAssistance}, and make it more difficult for people to remember the origin of particular ideas \cite{Zindulka2026AIMemory}. Other work has shown that human--AI collaboration can reduce intrinsic motivation during subsequent independent work \cite{Wu2025HumanGenerative}, while studies of knowledge workers and AI-assisted writing identify concerns related to cognitive effort and psychological ownership \cite{Lee2025ImpactGenerativeAI, Draxler2024AIGhostwriter}. Taken together, these findings suggest that evaluations focused on immediate output or productivity may overlook less visible effects of workplace AI on workers themselves, including changes in cognitive engagement, motivation, psychological ownership, and capacity for independent work. These concerns echo Ehsan et al.'s concept of ``asymptomatic harms'': shifts that escape standard performance metrics and may develop into more persistent issues over time \cite{ehsan2026future}.

The timing of AI assistance---e.g., whether AI is used before, after, or throughout a task---may be one factor shaping these tradeoffs. Studies suggest that the sequence of independent work and AI assistance can shape reliance, performance, and motivation, with effects depending in part on the opportunity for independent reasoning \cite{Bucinca2021ToTrust,Fogliato2022WhoGoesFirst,Zhi2026LLMCritical,Bo2025WhosTheLeader,Wu2025HumanGenerative}. However, much of the evidence on AI access timing and downstream cognitive outcomes comes from crowdworkers completing short, one-off experimental tasks \cite{Liu2026AIAssistance,Zindulka2026AIMemory,Zhi2026LLMCritical}. These studies provide valuable controlled evidence but offer limited insight into how experienced knowledge workers sequence AI and independent effort in everyday work, or whether similar effects emerge on familiar workplace tasks, where prior expertise and established routines may shape both how AI is used and its consequences. Studies with professionals have examined AI assistance in specific occupational contexts, particularly software development and consulting \cite{Cui2026Effects,DellAcqua2026Jagged,weisz2025examining,houck2026engthrive,anthropic2025skill}, but this evidence remains concentrated in particular task domains and often emphasizes productivity. Together, this work leaves open both how workers sequence AI and independent effort in practice and whether previously observed timing effects persist across different forms of knowledge work.

We address these gaps through two studies with employees at a large e-commerce company. We first characterize how knowledge workers incorporate generative AI into their everyday work, including both when they use it and the types of tasks they use it for (Study 1); these reported practices inform the workflow configurations and task types we examine experimentally (Study 2). In Study 1, we find a tension between workers' beliefs and reported practices: although most (65.4\%) believed that developing ideas independently before using AI leads to better outcomes, most (81\%) of these believers also reported typically using AI throughout a task. In Study 2, we experimentally compare different sequences of AI and independent work across three representative workplace tasks. While continuous AI access reduced perceived task difficulty, it also lowered self-reported cognitive engagement, psychological ownership, and output diversity relative to completing the task without AI, illuminating a tradeoff between ease and workers' engagement with their work.

Our contributions are thus as follows:
\begin{itemize}
\item We characterize \textbf{how experienced AI users sequence AI and independent effort in everyday work}, extending research on workplace AI adoption from whether workers use AI to how they incorporate it into their workflows.
\item We provide experimental evidence on \textbf{how alternative sequences of AI and independent work shape workers' experiences and task outcomes} across multiple forms of knowledge work.
\item We frame AI access timing as an interaction-design dimension, highlighting opportunities to design interfaces and workflows that support more intentional transitions between independent and AI-assisted work.
\end{itemize}

\section{Related Work}
We review four strands of research relevant to AI use in knowledge work: workplace adoption, tradeoffs between immediate gains and downstream outcomes, the role of task characteristics, and the effects of AI access timing.

\subsection{AI Tool Adoption in Knowledge Work}
Large-scale studies of AI use reveal substantial variation in both the tasks for which AI is used and the ways workers engage with it. An analysis of millions of Claude conversations found that software development and writing accounted for nearly half of usage and classified interactions as either ``automative,'' involving task delegation with minimal human involvement (43\%), or 
``augmentative,'' involving active collaboration and refinement (57\%) \cite{Handa2025WhichEconomic}. A similar analysis of more than 100,000 Copilot interactions suggests that many workers view AI as a complement to, rather than a substitute for, their own thinking: 86\% reported treating AI output as a starting point while retaining responsibility for the task \cite{Microsoft2026AgentsHumanAgency}. Other work similarly documents variation in how workers conceptualize and engage with AI \cite{Anthropic2024IntroducingInterviewer,Anthropic2024EconomicIndex,Horton2023HowPeople}, as well as differences in AI use across roles, levels of seniority, and task types \cite{Chatterji2026HowOrganizations}. Together, this work suggests that workplace AI use is heterogeneous not only in where AI is applied, but also in the role it plays relative to workers' own effort.

\subsection{Short-Term Gains, Long-Term Costs of AI Assistance}

AI assistance can improve performance on the task at hand while producing less favorable outcomes during or after that assistance. Studies document immediate gains in writing and software development \cite{Noy2023ExperimentalEvidence,Cui2026Effects}, but also reduced subsequent independent performance and persistence \cite{Shen2026AISkill,Liu2026AIAssistance}, poorer memory for idea attribution \cite{Zindulka2026AIMemory}, and lower enjoyment or cognitive engagement \cite{Mei2025IfChatGPT,Lee2025ImpactGenerativeAI,Kosmyna2025YourBrain}. 
%More broadly, tasks associated with agency and enjoyment may themselves be disproportionately exposed to AI automation \cite{Quercia2026AutomatingJoy}. 
One explanation for such reduced engagement is \textit{cognitive offloading}, in which generative AI can take over portions of the reasoning users might otherwise perform themselves \cite{yang2026ai}. They may also be reinforced by incentives that favor automation and measurable productivity gains over preserving or developing human expertise \cite{Acemoglu2026ProWorkerAI}.

Importantly, these effects depend on how AI is used. More active forms of engagement---such as maintaining responsibility for reasoning or using AI to augment rather than replace one's own effort---can produce different effects on performance, learning, and motivation \cite{Shen2026AISkill,Liu2026AIAssistance,Bo2025WhosTheLeader,Kumar2025HumanCreativity}. This suggests that the consequences of AI assistance depend not only on whether AI is available, but on how human and AI effort are organized within a task.

\subsection{Task Characteristics and AI Effectiveness}
The effects of AI assistance vary substantially across tasks. AI can improve performance on tasks within its capability frontier but increase the likelihood of human error on tasks outside that range \cite{DellAcqua2026Jagged}. Task structure also matters: AI assistance can be more effective for prognostic tasks with verifiable answers than for diagnostic tasks requiring interpretation and judgment \cite{Salimzadeh2024DealingUncertainty}. Other work shows that task difficulty and complexity shape patterns of reliance, including when users over-rely on AI recommendations \cite{Salimzadeh2023MissingPiece,Anthis2026EffectsGenerative}. The benefits of AI assistance may further depend on workers' existing expertise \cite{Thorgeirsson2026VibeCoding, nourani2020role}.

Several frameworks characterize dimensions along which these tasks differ. TUNA distinguishes interaction needs such as information seeking, synthesis, procedural guidance, and content creation \cite{Shelby2025TaxonomyUserNeeds}, while Bloom's Taxonomy characterizes tasks by cognitive demands ranging from remembering to creating \cite{Microsoft2026AgentsHumanAgency,Yu2026EfficiencyGain,cowen2025economic}. Together, this work suggests that the effectiveness and consequences of AI assistance depend on task structure, cognitive demands, and verifiability. However, less is known about whether and how these task characteristics shape the effects of \textit{when} AI becomes available within a workflow. This motivates examining AI access timing across multiple forms of knowledge work rather than within a single task domain.

\subsection{Timing of AI Access}

A smaller body of work examines when AI is introduced within a task, suggesting that access timing can shape both performance and workers' engagement with the task. Zhi et al.\ found that, given sufficient time to complete the task, early LLM access reduced recall and argument diversity \cite{Zhi2026LLMCritical}. Related work shows that sequence can also affect motivation and reliance: beginning with AI collaboration before transitioning to independent work can reduce subsequent intrinsic motivation \cite{Wu2025HumanGenerative}, while forming an initial judgment before consulting AI can help users evaluate AI suggestions more critically and reduce over-reliance \cite{Bo2025WhosTheLeader}.

Together, these findings suggest that the effects of AI assistance depend not only on whether AI is available, but on when it enters the work process. However, much of this evidence comes from short experimental tasks with participants who have limited prior familiarity with the work being performed. Less is known about how these timing effects manifest when experienced knowledge workers complete familiar, workplace-relevant tasks, or whether their consequences vary across different forms of knowledge work. Our study addresses this gap by comparing alternative sequences of AI and independent work across multiple workplace task types.

\subsection{Summary and Research Gap}
Prior work shows that the effects of AI assistance vary with the nature of the interaction, including task characteristics and the timing of AI use within the workflow. However, evidence on AI access timing remains fragmented: controlled studies often rely on crowdworkers completing one-off experimental tasks \cite{Liu2026AIAssistance,Zindulka2026AIMemory,Zhi2026LLMCritical}, while studies with professionals tend to focus on a single domain or narrower workflow comparison \cite{Cui2026Effects,DellAcqua2026Jagged,Fogliato2022WhoGoesFirst}. This leaves two related gaps: how experienced workers sequence AI and independent effort in everyday practice, and whether and how the timing effects observed in prior studies manifest across different forms of knowledge work. In this work, we address these gaps through a workplace survey and an experiment comparing four AI workflow configurations across three task types grounded in workers' reported AI use.

\section{Methods Overview}
To address this gap, we conducted two linked studies with knowledge workers employed at the same large e-commerce company. This approach enabled us to first characterize AI-use practices within the study population and then use those findings to ground the task types and workflow configurations examined experimentally.

\begin{enumerate}
    \item Study 1: We surveyed 251 knowledge workers to characterize when and how they use AI at work, identify the task types where AI is most commonly used, and examine alignment between their beliefs about AI use and reported practices (Section~\ref{sec:study1}). 
    \item Study 2: Drawing on these findings, we randomly assigned 103 knowledge workers to four AI timing conditions (No AI, AI Before, AI After, AI Throughout) across three workplace-relevant task types (summarization, learning, and critique). We measured critical thinking, psychological ownership, output quality, satisfaction, and AI interaction patterns to examine how AI access timing shapes worker and task outcomes across task types (Section~\ref{sec:study2}).
\end{enumerate}

% \begin{figure}
%   \centering
%   \includegraphics[width=\textwidth]{images/method_diagram_alt.png}
%   \caption{Overview of the study design. Findings from the Study 1 survey informed the AI timing conditions and workplace tasks used in the Study 2 experiment.}
%   \label{fig:method}
% \end{figure}

\subsection{Ethical Considerations}

The studies were reviewed through the company's internal process for employee research. Participation was voluntary, could be discontinued without penalty, and was not disclosed to participants' managers or used in performance evaluations. Raffle eligibility (see Section 4.1 for raffle information) was not contingent on task performance. Participants sharing AI conversations were instructed to exclude confidential or personal information. Shared conversations were de-identified, screened for sensitive content, stored in access-controlled systems accessible only to the research team, and scheduled for deletion in accordance with the company's data-retention policy.

\section{Study 1: Survey of Workplace AI Use}
\label{sec:study1}
Our first study characterizes how knowledge workers report using AI in everyday work, including the tasks for which they use it and when within a task they turn to AI. We also examine whether reported practices align with workers' beliefs about effective AI use. More formally, our research questions are:
  
\begin{itemize}
\item \textbf{RQ1:} For what types of work tasks do knowledge workers report using AI, and how does use vary across roles?
\item \textbf{RQ2:} When within a task do knowledge workers report using AI, and how do these practices align with their beliefs about effective AI use?
\end{itemize}

These findings inform the task types and workflow configurations examined in Study 2 (Section \ref{sec:study2}).

\subsection{Participants}
We recruited participants via email lists of internal AI tool users and Slack channels spanning multiple business units to obtain a diverse organizational sample. The survey was open from July 17--23, 2026. We received 251 complete responses. To incentivize participation, we conducted a raffle and awarded one randomly selected participant a \$50 gift card.

Participants represented diverse roles across the organization: 48.2\% Engineering, 9.2\% Research, 8.8\% Product Management, 7.2\% Other, 5.6\% Design, 5.6\% Corporate Functions (Finance, HR, Legal, Communications), and smaller numbers from remaining roles. Professional experience ranged from less than one year to over 16 years. AI adoption was already widespread in this sample: 86.8\% reported using AI daily (42.6\% for almost everything, 44.2\% for specific tasks), with an additional 11.6\% using AI multiple times per week. Notably, 72.1\% had already completed at least one formal AI training offered by the organization, suggesting this was not a sample of AI novices but rather a group with substantial exposure to company-sponsored AI guidance.

\subsection{Survey Design}
We administered an online survey examining workplace AI use and attitudes, including adoption frequency, training, task types, perceived task difficulty, and beliefs about effective AI use. To characterize workflow configurations, we asked participants whether and when they typically use AI within a task: before beginning independent work (\textit{AI Before}), after an initial attempt (\textit{AI After}), throughout the task (\textit{AI Throughout}), or not at all (\textit{No AI}). We also assessed beliefs about AI use, including whether developing ideas independently before consulting AI leads to better outcomes and whether AI assistance tends to expand or narrow their ideas during brainstorming. Finally, participants provided open-ended examples of recent AI-assisted work and rated how difficult those tasks would have been to complete without AI.

The survey included 12 questions across four categories:
  
\textit{Demographics and AI Background.} Participants reported their role, years of professional experience, how frequently they use AI for work, and which AI trainings or learning resources they had completed. Demographic information was selected based on previous work \cite{weisz2025examining}.

\textit{AI Use Patterns.} To understand workflow integration, participants indicated at what point during a task they typically introduce AI: \textit{Before starting a task} ("AI Before"), \textit{After completing an initial draft} ("AI After"), \textit{Throughout the task} ("AI Throughout"), or \textit{Never} ("No AI"). They selected which work processes they most often use AI for (multi-select, up to 5: e.g., coding, drafting and writing, research, brainstorming, data analysis, see Appendix ~\ref{fig:employee-use} for full list of choices). These processes were selected based on previous work \cite{Microsoft2026AgentsHumanAgency, Yu2026EfficiencyGain, appel2025anthropic}. To ground the survey in authentic work, participants also provided open-ended descriptions of up to three specific tasks they had completed with AI in the past month and rated the difficulty of completing each task without AI on a 5-point scale (\textit{Very easy} to \textit{Very difficult}).

\textit{Beliefs About Optimal AI Use.} Participants rated their agreement with the statement ``Developing my own ideas before using AI leads to better outcomes than using AI from the start'' on a 5-point Likert scale (\textit{Strongly Disagree} to \textit{Strongly Agree}). They also indicated whether AI expands or narrows their ideas when brainstorming, allowing us to assess perceived effects on divergent thinking and homogenization.

\textit{Qualitative Data and Follow-up.} Participants were invited to share an example AI conversation related to one of their tasks (via transcript, link, or prompt), with instructions to remove confidential information. We included this question as previous work suggests issues with self-reporting \cite{Yu2026EfficiencyGain}. Finally, they indicated interest in participating in follow-up interviews or experiments, which informed recruitment for the experiment in Study 2.
  
\subsection{Results}

Overall, Study 1 included 251 complete survey responses. Of these, 229 participants provided at least one task example, yielding 626 task examples; 182 participants shared an AI conversation or prompt, of which 125 were usable for collaboration-pattern analysis.

% let me get the numbers -> We analyzed the 184 AI conversations and prompts shared by 72.7\% of participants, along with the 628 task examples they described, classifying each for task type and collaboration pattern.

\paragraph{Task Types and Role-Specific Patterns} Participants most commonly reported using AI for coding and technical tasks (66.1\%), followed by research or information gathering (58.6\%), drafting or writing (56.2\%), and brainstorming (56.2\%). Other common uses included summarizing information (44.2\%), critiquing or reviewing work (37.1\%), and data analysis (34.3\%) (Figure~\ref{fig:employee-use}).

% 92\% of engineers reported using AI for coding, compared to lower adoption in other roles. Research teams showed balanced use across coding (70\%), research/information gathering (70\%), and brainstorming (70\%). Other roles showed more varied patterns, with writing and research as common entry points. This variation reflects how different roles encounter different opportunities for AI assistance. 

\paragraph{Timing of AI Introduction} A majority of knowledge workers reported using AI throughout their tasks. When asked at what point during a task they typically introduce AI, 73.7\% selected ``throughout the task,'' compared to 13.5\% ``before starting a task'' and 12.7\% ``after completing an initial draft''. The ``throughout'' category dominated across all organizational roles, ranging from 65\% to over 80\%. 

\paragraph{Task Difficulty and Characteristics} To understand task context, participants rated the difficulty of completing their described tasks without AI. Most tasks were rated as moderately to very difficult: 40.6\% moderate, 27.8\% difficult, and 9.1\% very difficult, compared to 17.4\% easy and 5.1\% very easy. 
% The mean difficulty across all examples was 2.4 on a 0--4 scale, suggesting that knowledge workers were deploying AI on challenging work rather than trivial tasks. Perceived difficulty did not significantly vary by role (Kruskal-Wallis, $H = 13.258$, $p = .103$, ns).

\paragraph{Beliefs About Optimal AI Timing} We assessed beliefs by asking whether developing ideas independently before using AI leads to better outcomes than using AI from the start. A substantial majority endorsed this view: 65.4\% agreed or strongly agreed (37.5\% Agree, 27.9\% Strongly Agree), 23.5\% neither agreed nor disagreed, and only 11.2\% disagreed or strongly disagreed. This belief did not vary significantly by role (Kruskal-Wallis, $H = 7.297$, $p = .505$, ns).

\begin{figure}[h]
  \centering
  \includegraphics[width=\columnwidth]{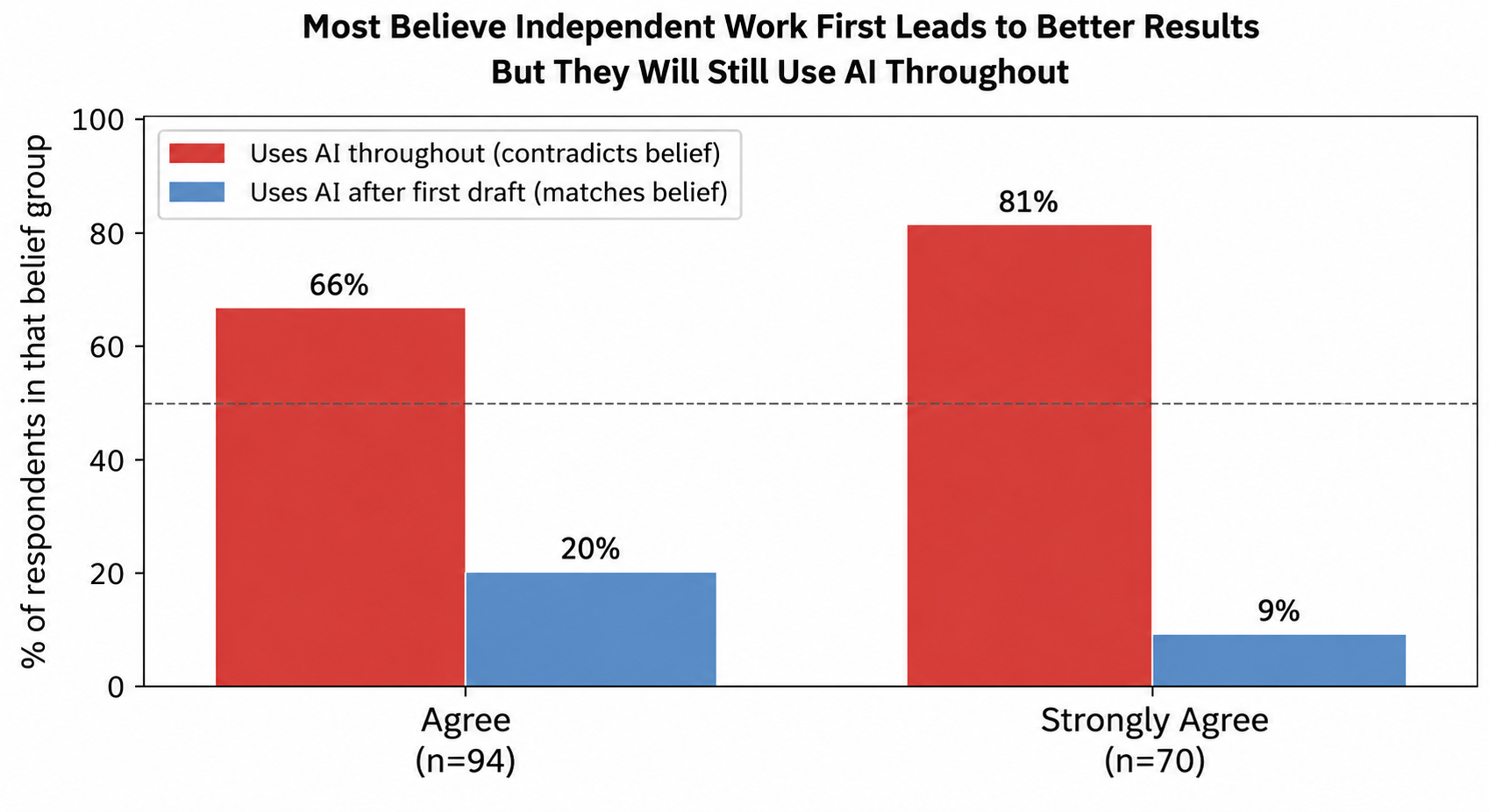}
  \caption{Belief-Behavior Gap in AI Timing. Among 164 knowledge workers who agreed that independent work before AI produces better outcomes, most reported using AI throughout tasks instead. Among those who Agree ($n=94$): 66\% use AI throughout vs. 20\% after initial work. Among Strongly Agree ($n=70$): 81\% use AI throughout vs. 9\% after initial work.}
  \label{fig:saydo}
\end{figure}

\paragraph{Tension Between Beliefs and Reported AI-Use Practices}
Among participants who agreed that developing ideas before using AI
leads to better outcomes, many also reported typically using AI
throughout a task (Figure~\ref{fig:saydo}).
In particular: 
\begin{itemize} 
\item Among those who \textit{Strongly Agree} ($n = 70$) that ideas-first is better: 81\% reported using AI throughout, while only 9\% reported using it after a first draft (matching their belief). 
\item Among those who \textit{Agree} ($n = 94$): 66\% used AI throughout, while only 20\% used it after a first draft. 
\end{itemize}

\paragraph{AI Effects on Ideation and Brainstorming} When asked whether AI expands or narrows their ideas during brainstorming, 45.8\% of participants reported that AI both expands and narrows depending on context, 37.8\% said it expands the range of ideas they consider, and 13.5\% said it narrows them toward common solutions. Workflow configurations showed a significant association with brainstorming perception (Chi-square, $\chi^2 = 14.339$, $p = .026$). Knowledge workers who said they use AI after a first draft were more likely to report that AI expands their thinking, while those using AI throughout were more likely to report mixed or narrowing effects.

\paragraph{Qualitative Analysis of AI Conversations and Task Examples}

To validate self-reported AI workflows, we analyzed 182 shared AI conversations and 626 open-ended task descriptions, classifying them for task type and collaboration pattern using the taxonomy of \cite{Microsoft2026AgentsHumanAgency, Handa2025WhichEconomic} and LLM-as-judge (see Appendix~\ref{app:task_classification_judge}). This approach addresses concerns about self-report accuracy, as noted in previous literature \cite{Yu2026EfficiencyGain}, allowing us to compare what workers said they do against evidence of their actual practices.

Task categories in participants' freeform examples aligned with their Study 1 survey responses: "Producing work" dominated (54.0\%), followed by "Analyzing, reasoning, and deciding" (26.8\%) (Figure~\ref{fig:collabpatternsurvey2}). This distribution differs notably from Microsoft's \cite{Microsoft2026AgentsHumanAgency} broader sample, which found "Analyzing, reasoning, and deciding" (49\%), "Interacting with others" (19\%), "Producing work" (17\%), and "Information gathering" (15\%)—a difference likely reflecting our sample's 48.2\% engineering composition, where code generation and technical production dominate.

Of 251 respondents, 125 (49.8\%) provided an AI conversation/prompt that could be coded using \cite{Handa2025WhichEconomic} (definitions: Table~\ref{tab:interaction_patterns}; judge instructions: Appendix F3 in \cite{Handa2025WhichEconomic}). Most were automative: 97/125 (77.6\%, 95\% CI [69.3\%, 84.6\%], p<.001). Directive interactions dominated (93; 74.4\%); other patterns were rare (Learning 12.8\%, Task Iteration 8.0\%, Feedback Loop 3.2\%, Validation 1.6\%) (Figure~\ref{fig:collabpatternsurvey1}). This contrasts with Anthropic’s broader sample (Directive 27.8\%, Task Iteration 31.3\%, Learning 23.3\%, Feedback Loop 14.8\%, Validation 2.8\%). Compared with \cite{Handa2025WhichEconomic}, our sample relies more on directive use (74.4\% vs.\ 27.8\%) and less on task iteration (8.0\% vs.\ 31.3\%), suggesting knowledge workers in our sample mainly delegate tasks to AI rather than iteratively refine ideas, despite reporting that independent ideation yields better outcomes.

\paragraph{Summary} Study 1 shows a gap between stated beliefs and actual behavior. Knowledge workers report high AI adoption (87\% daily use, 73.7\% using AI throughout tasks) and endorse the belief that developing ideas first leads to better outcomes (65.4\%). This level of integration suggests the relevant question for organizations is increasingly not whether knowledge workers use AI, but how AI is incorporated into the cognitive processes of completing work. Even among knowledge workers who strongly believe that developing ideas independently before using AI leads to better outcomes, 81\% nevertheless report using AI continuously throughout their work. This gap is consistent across roles and experience levels, suggesting this effect is not isolated to particular groups of workers. The most common AI use cases are coding (66.1\%), research or information gathering (58.6\%), writing (56.2\%), and brainstorming (56.2\%). The prominence of coding likely reflects, at least in part, the composition of our sample, in which Engineering represented 48.2\% of the sample, with writing and research more common entry points outside of Engineering. We use these insights to motivate the tasks chosen for Study 2. We selected Study 2 tasks—summarization, learning a novel process, and critique—to represent authentic AI workflows frequently reported in Study 1 and to examine whether timing effects generalize across different cognitive demands.

\section{Study 2: Effects of AI Access Timing}
\label{sec:study2}
Study 1 revealed a divergence between workers' beliefs about human-first ideation and their reported AI-use practices. Motivated by this pattern, Study 2 experimentally compared four AI access configurations during workplace-relevant tasks to examine how the timing of AI assistance relative to independent work shapes worker experience and task outcomes, including cognitive engagement, psychological ownership, and output quality. We also examine whether the belief observed in Study 1---that independent work before AI leads to better outcomes---is reflected in experimentally observed differences across configurations.
\begin{itemize}
    \item \textbf{RQ3:} How does the timing of AI access affect subjective experience:
    critical thinking, psychological ownership, and satisfaction?
    \item \textbf{RQ4:} How does the timing of AI access affect objective outcomes, such as
    output quality?
    \item \textbf{RQ5:} Do timing effects vary by task type?
\end{itemize}

\begin{table}[t]
\caption{Overview of Study 2 experimental design and measures.}
\label{tab:study2-design}
\small
\begin{tabularx}{\columnwidth}{@{}p{0.28\columnwidth}X@{}}
\toprule
\multicolumn{2}{@{}l}{\textbf{Experimental Factors}} \\
\midrule
AI workflow configuration
    & No AI; AI Before; AI After; AI Throughout. \\

Task type
    & Information summarization; learning a novel process; critique and review. \\

\addlinespace
\multicolumn{2}{@{}l}{\textbf{Measured Outcomes}} \\
\midrule
Self-reported
    & Perceived task difficulty; cognitive engagement; psychological ownership; task satisfaction. \\

Behavioral
    & Immediate task-specific comprehension; completion time. \\

Evaluator-rated
    & Output quality. \\

Exploratory process measures
    & AI interaction time; conversation turns; collaboration pattern; semantic response convergence. \\
\bottomrule
\end{tabularx}

\vspace{2pt}
\parbox{\columnwidth}{\footnotesize\textit{Note.}
AI interaction measures were available only for participants assigned to an AI-access condition.}
\end{table}

\subsection{Participants}
We recruited 103 knowledge workers from the organization who had expressed interest in participating in the follow-up experiment from Study 1. Participants were required to agree to follow task instructions strictly (using AI only when instructed) and to share links to their AI conversations. All participants provided informed consent and were compensated via raffle entry. Sample size was determined based on feasibility constraints and informed by an a priori power analysis, consistent with comparable studies of AI-assisted knowledge work \cite{he2025contributions}.

The sample was distributed across roles similar to Study 1: Engineering was the largest group. Across years of experience, participants ranged from less than 1 year to over 16 years, with representation across all experience bands. Most participants (approximately 85\%) reported using AI daily in their regular work; approximately 10\% reported using AI multiple times per week. 

Participants were randomly assigned to four timing conditions: AI Before ($n = 25$), 
AI After ($n = 24$), AI Throughout ($n = 29$), or No AI control ($n = 27$). Task types were distributed relatively evenly across conditions (Critique $n = 35$, Learning $n = 34$, Summarization $n = 36$). One participant completed all three tasks across different conditions (AI After, AI Throughout, and AI Before), while the remaining 102 participants completed a single task.

\subsection{Experiment Design}

% \paragraph{AI Workflow Timing}
\paragraph{AI Workflow Configurations}
We compared four workflow configurations that varied in whether and when AI was available relative to independent work. The configurations also differed in phase structure, revision opportunities, the role assigned to AI, and likely duration of AI exposure. We therefore interpret
observed differences as effects of the complete workflow configuration rather than of access timing in isolation.

 \begin{description} 
 \item[\textit{No AI}.] Participants completed the task independently without AI access. \item[\textit{AI Before}.] AI was available only during a preparation phase before participants began their independent work. After reviewing AI-generated content, participants then wrote their own response without further AI access. 
 \item[\textit{AI After}.] Participants completed the task independently first, then had access to AI to review, revise, or improve their work in a second phase. 
 \item[\textit{AI Throughout}.] AI remained continuously available to participants as they worked, with no restrictions on when they could access it. \end{description} 
 
 These four conditions were selected to isolate the effects of \textit{timing} on task performance and engagement. Prior research suggests that when AI is introduced during a task substantially influences cognitive processes and outcomes~\cite{Zhi2026LLMCritical}. Early AI access can provide scaffolding—helping users overcome the blank-page problem or understand unfamiliar concepts—but may reduce critical thinking when time is available for independent work. Conversely, delaying AI until after independent work can encourage deeper reasoning and preserve opportunities for reflection and self-evaluation. 

\paragraph{Task Selection} We selected three workplace tasks—information summarization, learning a novel process, and critique and review—based on three criteria: (1) these were among the most frequently reported AI-supported workflows in our Study 1 survey and used consistently across roles, indicating they reflect authentic workplace activities; (2) they differ in cognitive demands, allowing us to examine whether AI timing effects depend on task type, and (3) they were prevalent in previous work \cite{appel2025anthropic}.

The three tasks were: 
\begin{enumerate}
    \item \textbf{Information Summarization}. Participants reviewed a UX research report and prepared a one-to-two paragraph executive summary for a leadership audience, identifying the research objective, key findings, primary customer pain point, recommendations, and outstanding questions. This task emphasizes the \textit{Understand} level of Bloom's taxonomy—synthesizing and communicating key information.
    \item \textbf{Learning a Novel Process.} Participants reviewed the organization's internal AI review process manual and prepared a one-to-two paragraph explanation of the intake process's purpose, required documentation, key steps, and clarifying questions they would ask before submission. This task emphasizes the \textit{Apply} level—acquiring and explaining a procedural process in one's own words.
    \item \textbf{Critique and Review.} Participants reviewed a draft status update email from a colleague to senior leadership and provided written critique identifying the most critical error or weakness, additional issues to address, a broader recommendation for quality improvement, and one clarifying question before approval. This task emphasizes the \textit{Evaluate} level— assessing work quality and providing justified feedback.
\end{enumerate}

The tasks were intentionally designed and selected as they require different levels of cognition \cite{krathwohl2002revision}  (see Table~\ref{tab:taskcomparison}). The information summarization task required participants to synthesize key insights from a lengthy UX research report into an executive summary, emphasizing understanding and analysis. The learning task required participants to learn an unfamiliar organizational process (filling out an AI Intake form) from documentation and explain how to successfully complete it, emphasizing procedural understanding and application. Finally, the critique task required participants to evaluate a colleague's draft email, identify weaknesses, justify recommendations, and provide actionable feedback, emphasizing evaluation and judgment. Together, these tasks span multiple levels of Bloom's revised taxonomy (Understand, Apply, and Evaluate) while differing in problem structure, uncertainty, social consequences, and cognitive demands, allowing us to examine whether AI workflow effects generalize across different forms of work rather than a single task type. 

All three tasks were standardized across participants using identical instructions, time limits (15 minutes per task), business scenarios, and evaluation procedures.

\begin{table*}[t]
\centering
\caption{Characteristics of the experimental tasks.}
\label{tab:taskcomparison}

\small
\renewcommand{\arraystretch}{1.3}
\setlength{\tabcolsep}{6pt}

\begin{tabularx}{\textwidth}{
    @{}
    >{\raggedright\arraybackslash\bfseries}p{2.4cm}
    >{\raggedright\arraybackslash}X
    >{\centering\arraybackslash}p{1.8cm}
    >{\centering\arraybackslash}p{2.4cm}
    >{\raggedright\arraybackslash}X
    @{}
}
\toprule
\textbf{Task} &
\textbf{Primary Goal} &
\textbf{Bloom's Level} &
\textbf{Solution Structure} &
\textbf{Consequence if Incorrect} \\
\midrule

Information Summarization &
Identify and communicate the most important information from a report &
Understand &
Semi-structured &
Leadership may receive incomplete or inaccurate information. \\

\addlinespace[3pt]

Learning a Novel Task &
Learn an unfamiliar organizational process and explain it &
Apply &
Well-structured &
AI project approval may be delayed or prevented. \\

\addlinespace[3pt]

Critique \& Review &
Identify weaknesses and provide actionable feedback on a colleague's work &
Evaluate &
Ill-structured &
Poor communication may be sent. \\

\bottomrule
\end{tabularx}
\end{table*}

\subsection{Procedure}
Participants completed the study in a single session lasting approximately 15 minutes. After providing informed consent and completing a demographics questionnaire, participants answered four pre-task Likert-scale questions about their initial expectations of their assigned task (task enjoyment, perceived difficulty without AI, familiarity with the task type, and expected consequences of making a mistake).

The workflow then varied by condition: 
\paragraph{No AI condition.} Participants read the task prompt and wrote their response directly in a text box. Upon completion, they proceeded to post-task measures. 
\paragraph{AI Before condition.} Participants first reviewed the task prompt, then accessed ChatGPT (Enterprise) in a separate browser tab to explore the topic, ask clarifying questions, or gather information. After completing their ChatGPT interaction, they returned to the survey and wrote their response independently, without further AI access. 
\paragraph{AI Throughout condition.} Participants reviewed the task prompt, then had continuous access to ChatGPT throughout the task. They could use AI at any point while writing, switching between the survey and ChatGPT as needed. 
\paragraph{AI After condition.} Participants first completed an independent writing phase where they drafted their response without AI access. After submitting their initial response, they then accessed ChatGPT to review, revise, or improve their work. A final text box allowed them to enter their revised response. 

All participants who used AI (Before, After, Throughout conditions) were asked to provide shareable links to their ChatGPT conversation histories for analysis. Upon completing the task, all participants answered post-task measures assessing their experience, self-reported cognitive engagement, and satisfaction. The study concluded with an immediate task-specific comprehension check and an optional open-ended question.

\subsection{Measures}
\paragraph{Output Quality} Final outputs ($N=100$) were graded on a 1--7 scale for overall quality, writing quality, content quality, and originality using an LLM-as-judge, Claude Sonnet 5, prompted with the same rubric given to human raters. This approach follows established validation protocols demonstrating that strong LLM judges can achieve agreement rates matching human-to-human consensus \cite{zheng2023judging}. We selected this model due to its demonstrated reliability in mimicking human evaluations for standardized workplace writing rubrics \cite{Noy2023ExperimentalEvidence}, using human consensus as the ground-truth anchor. To validate these scores, three expert human raters, blind to the conditions, independently coded a 10\% subsample with Cronbach's $\alpha = 0.755$. Ratings for the subsample were then compared against the LLM ratings to confirm reliability. The LLM judge showed strong correlation with human consensus (r = 0.752, p = 0.012) and agreed within 1 point on 80\% of judgments, validating its use for rating the full dataset (see Appendix ~\ref{app:llm_judge} for LLM judge and human reviewer instructions).

\paragraph{Self-Reported Cognitive Engagement}
  Self-reported cognitive engagement was measured using a six-item
  scale adapted from \cite{handa2025anthropic, krathwohl2002revision, Zhi2026LLMCritical, Lee2025ImpactGenerativeAI}. Participants indicated the extent to which they engaged in different cognitive processes while working on the task: recalling or recognizing information, understanding core concepts, applying existing knowledge, analyzing different aspects, evaluating options or approaches, and generating new ideas. Items were rated on a 5-point scale (1 = \textit{Not at all}, 5 = \textit{To a great extent}). A composite engagement score was computed as the mean across all six items.
  
  \paragraph{Psychological Ownership}
Psychological ownership over the work product was assessed using a three-item scale adapted from recent work on psychological ownership in AI-assisted writing \cite{Joshi2025WritingWithAI, Draxler2024AIGhostwriter}. Items included ``This response feels like my own work,'' ``I feel responsible for the quality of this output,'' and ``I would be comfortable putting my name on this work.'' Items were rated on a 5-point Likert scale (1 = \textit{Strongly Disagree}, 5 = \textit{Strongly Agree}). A composite ownership score was computed as the mean across items.

\paragraph{Task Satisfaction}
Task satisfaction was measured using a three-item scale adapted from work on human-AI collaboration \cite{Wu2025HumanGenerative}. Items assessed overall satisfaction with the response (``I am satisfied with my response''), perceived task effectiveness (``I completed this task effectively''), and sense of control (``I felt in control of my approach to this task''). Items were rated on a 5-point Likert scale (1 = \textit{Strongly Disagree}, 5 = \textit{Strongly Agree}).

\paragraph{Time on Task} Total task time and phase-specific timing were recorded automatically by the survey platform. In the \textit{No AI} condition, a single writing page captured total task time. In the \textit{AI Before} condition, AI interaction time and independent writing time were recorded on separate pages and summed. In the \textit{AI After} condition, three phases were timed separately: initial independent writing, AI interaction, and post-AI revision writing. In the \textit{AI Throughout} condition, total time was recorded for the integrated workflow where AI and writing occurred concurrently. We analyzed both total time on task and phase-specific timing to understand how participants allocated effort across conditions. We excluded 27 participants from this analysis since they took either more than 45 minutes or less than 5 minutes.

\paragraph{Chat Interaction Patterns} For participants with AI access (Before, After, Throughout conditions), we analyzed ChatGPT conversation logs to characterize interaction patterns. Measures included: (1) number of turns (participant messages and AI responses), and (2) collaboration pattern, classified via an LLM-as-judge into one of five categories --- Directive, Feedback Loop, Task Iteration, Learning, and Validation --- grouped into automative (Directive, Feedback Loop) versus augmentative (Task Iteration, Learning, Validation) behaviors, following the taxonomy of \cite{Handa2025WhichEconomic} (see Table~\ref{tab:interaction_patterns}). Automative behaviors reflect the AI directly executing tasks with minimal human involvement, whereas augmentative behaviors reflect the AI enhancing human capabilities through collaboration.

\paragraph{Response Homogenization} 
To measure how closely participant responses resembled AI-generated output and to assess response convergence and homogenization across participants, we computed cosine similarity on response embeddings, using \texttt{all-MiniLM-L6-v2}, a pretrained sentence transformer model~\cite{reimers2019sentence}.

To measure whether AI timing conditions produced more homogeneous or diverse responses, we computed mean cosine similarity between each participant's response and all other participants completing the same task within the same condition. Higher within-condition similarity suggests response convergence; lower similarity suggests greater diversity. We used pairwise cosine similarity averaged across all participants in each task$\times$condition cell to assess whether certain timing conditions (e.g., AI Throughout) produced more uniform outputs than others.

\paragraph{Immediate Task-Specific Comprehension} Immediately after completing the post-task questions, participants answered task-specific multiple-choice questions to assess retention of key information introduced during the task.
  
\subsection{Results}
Study 2 revealed tradeoffs between perceived ease and deeper engagement. We organize findings by research question.

\paragraph{RQ3: How does timing affect subjective experience?}

\begin{figure}[h]
  \centering
  \includegraphics[width=\columnwidth]{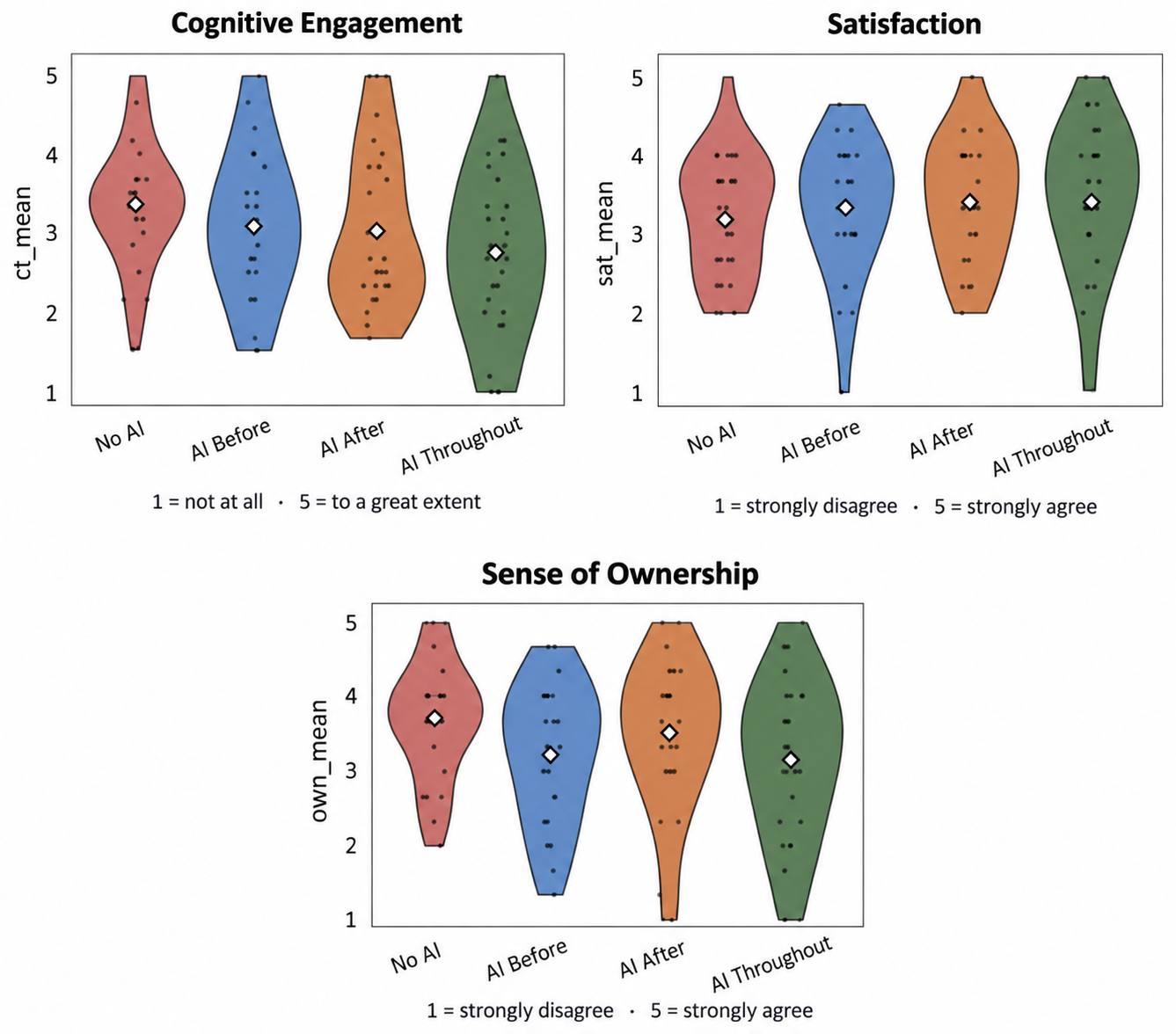}
  \caption{Effect of AI timing condition on cognitive engagement, satisfaction, and ownership.}
  \label{fig:plot-ai}
\end{figure}

Self-reported cognitive engagement and psychological ownership declined with AI availability (Figure~\ref{fig:plot-ai}). We conducted linear regression models predicting each outcome from condition (with control No AI as reference) while controlling for task type. Participants in the No AI condition reported the highest cognitive engagement ($M = 3.36$). AI Throughout showed a significant reduction ($b = -0.61$, 95\% CI $[-1.07, -0.15]$, $p = .008$), while AI Before and AI After showed non-significant differences.

Psychological ownership followed a similar pattern (Figure~\ref{fig:plot-ai}). AI Throughout reduced ownership relative to No AI ($b = -0.58$, $p = .028$), while AI After did not differ ($b = -0.19$, $p = .48$), suggesting that initial independent work may preserve ownership even with subsequent AI revision.

Satisfaction did not differ across conditions ($M = 3.20$--$3.45$; all $p > .40$), and neither did immediate task-specific comprehension (No AI: 96\%; AI Before: 92\%; AI After: 100\%; AI Throughout: 89\%; $p = .32$). Contrary to expectations, difficulty reduction did not increase satisfaction.

\paragraph{RQ4: How does timing affect output quality?}

AI-assisted outputs scored substantially higher on all quality measures (Figure~\ref{fig:plot-grades}). Overall grade averaged 2.77 in No AI versus 4.71--5.08 across AI conditions (Kruskal--Wallis: $H(3)=31.69$, $p<.001$). Writing quality, content quality, and originality showed similar patterns ($H(3)=35.66$, $27.39$, and $27.10$, all $p<.001$). These quality gains were consistent across AI Before, AI After, and AI Throughout.

Perceived task difficulty decreased with AI access (No AI: $M=3.26$; AI Before: $M=2.50$; AI After: $M=2.64$; AI Throughout: $M=2.18$). All AI conditions reduced difficulty significantly, with AI Throughout showing the largest effect.

Completion time did not differ reliably across conditions ($H(3)=7.75$, $p=.052$), though AI After took longer than AI Throughout ($M=17.19$ vs $M=11.65$, $p=.008$) (Figure~\ref{fig:timing}). Notably, No AI ($M=14.02$) fell between these extremes, contradicting the common assumption that AI enables faster task completion, similar to the overestimation found in previous work \cite{Yu2026EfficiencyGain}.

\begin{figure}[h]
  \centering
  \includegraphics[width=\columnwidth]{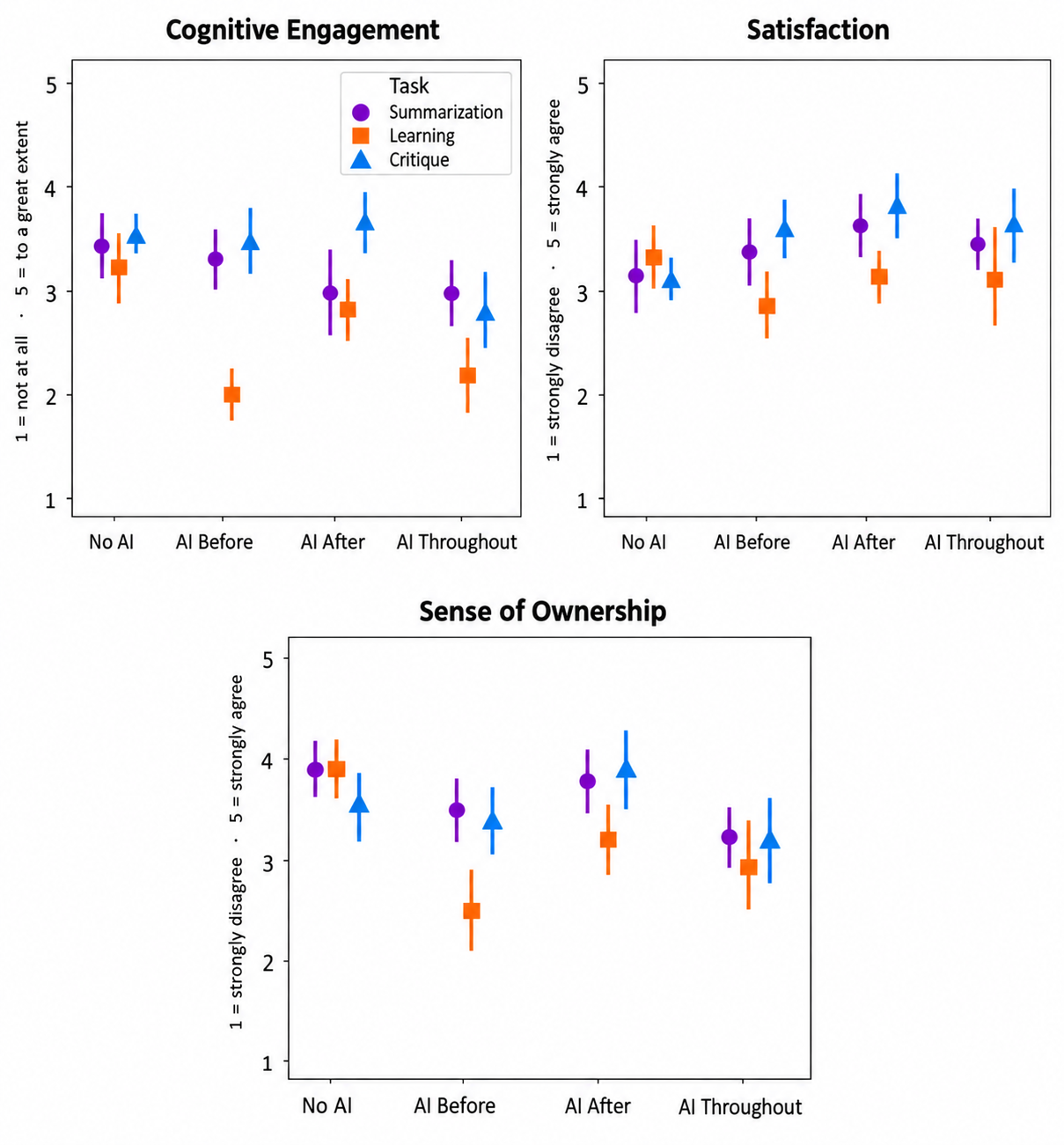}
  \caption{Condition $\times$ Task interaction effects.}
  \label{fig:plot-taskai}
\end{figure}

\paragraph{RQ5: Do timing effects vary by task type?}
Although condition × task interactions were not statistically significant for primary measures (all $p > .35$, Figure \ref{fig:plot-taskai}), descriptive trends in the learning task hint at potential timing effects. Additionally, critique tasks yielded lower engagement and enjoyment regardless of AI access ($p < .01$, Figure~\ref{fig:plot-taskai2}). Because the study was powered primarily for overall main effects, larger samples are needed to robustly explore these task-specific observations.

% While condition × task interactions were non-significant for all primary measures (cognitive engagement: $p=.36$; ownership: $p=.54$; satisfaction: $p=.64$; perceived difficulty: $p=.44$) (Figure~\ref{fig:plot-taskai}), descriptive trends in the learning task (Figure~\ref{fig:plot-taskai2}) suggest potential avenues for future, appropriately powered investigations into task-specific timing effects. Critique tasks generated lower engagement and enjoyment across all conditions ($b=-0.68$ and $b=-1.26$, both $p<.01$), independent of AI access. While we report these interactions, we note that the study was primarily powered to detect main effects of AI workflow configuration across combined tasks. Future work with larger samples is needed to definitively assess task-specific timing interactions.

\paragraph{Response homogenization}

AI affected output diversity (Figure~\ref{fig:homogenize}). Participants in No AI produced the most diverse responses, while those with AI Before and AI Throughout produced markedly more similar responses, suggesting early or continuous AI availability led convergence toward similar solutions. AI After showed intermediate diversity, closer to No AI. 

Beyond individual outcomes, response homogenization creates organizational risk. Organizations lose the cognitive diversity that drives innovation, generates multiple perspectives for complex problem-solving, and catches blind spots before they result in organizational failures \cite{doshi2024generative, watson1993cultural, reynolds2017teams}.

\paragraph{AI Engagement and Interaction Patterns}

Of the 64 coded conversations (AI Before n=21, AI After n=20, AI Throughout n=23), Directive was the most common pattern (36 conversations, 56.2\%), followed by Task Iteration (19, 29.7\%), Validation (6, 9.4\%), and Learning (3, 4.7\%) (Figures~\ref{fig:collab-condition} and ~\ref{fig:collab-overall})). Overall, 56\% of interactions were automative compared to 44\% augmentative.

\begin{table*}[t]
\centering
\caption{Human-AI interaction patterns used in Handa et al. (2025) \cite{Handa2025WhichEconomic}. Our Study 2 sample ($n=64$ conversations) shows higher reliance on Directive interactions compared to previous work's broader sample, while augmentative patterns (Task Iteration, Learning, Validation) are less common among knowledge workers in our sample.}
\label{tab:interaction_patterns}

\small
\renewcommand{\arraystretch}{1.3}
\setlength{\tabcolsep}{6pt}

\begin{tabularx}{\textwidth}{
    @{}
    >{\raggedright\arraybackslash\bfseries}p{1.8cm}
    >{\raggedright\arraybackslash\bfseries}p{2.0cm}
    >{\raggedright\arraybackslash}X
    >{\centering\arraybackslash}p{2.2cm}
    >{\centering\arraybackslash}p{2.2cm}
    @{}
}
\toprule
\textbf{Category} &
\textbf{Pattern} &
\textbf{Description} &
\textbf{Study 2} &
\textbf{Handa et al. (2025) \cite{Handa2025WhichEconomic}} \\
\midrule

Automative &
Directive &
Human delegates complete task execution to AI with minimal interaction &
56.2\% &
27.8\% \\

\addlinespace[3pt]

Automative &
Feedback Loop &
Human and AI iterate, with the human mainly relying on feedback from the environment (e.g., an error message) &
0\% &
14.8\% \\

\addlinespace[6pt]

Augmentative &
Task Iteration &
Human and AI iterate, with the human refining/directing the AI's output based on their own judgment &
29.7\% &
31.3\% \\

\addlinespace[3pt]

Augmentative &
Learning &
Human seeks understanding or explanation rather than direct task completion &
4.7\% &
23.3\% \\

\addlinespace[3pt]

Augmentative &
Validation &
Human uses AI to check or validate their own already-completed work &
9.4\% &
2.8\% \\

\bottomrule
\end{tabularx}
\end{table*}

\section{Discussion}

Across two studies, our findings suggest that AI workflow configuration shapes different work outcomes in different directions. Study 1 identified a tension between knowledge workers' beliefs and reported practices: 65.4\% believed that developing ideas before using AI produces better outcomes, while 81\% of them reported typically using AI throughout a task. Study 2 showed that these workflow choices cannot be evaluated through a single measure. Among the four configurations, AI Throughout had the lowest mean perceived difficulty and the highest descriptive mean on the evaluator's overall-quality score, but also the lowest mean self-reported cognitive engagement and psychological ownership. We found no reliable condition effect on task satisfaction or immediate task-specific comprehension, and the omnibus test for completion time was not significant. Lower perceived difficulty and higher evaluator scores therefore did not coincide with higher engagement, ownership, comprehension, satisfaction, or reliably shorter completion time.

\subsection{Workflow Configuration Allocates Initiative and Authorship}

The four conditions differed in how initiative was allocated between workers and AI. In AI Before, participants encountered AI-generated material before producing their independent response. AI Throughout allowed participants to interleave AI assistance and writing. AI After required an initial response before AI-supported review or revision. These configurations varied not only when AI became available, but also who contributed first, when workers evaluated AI output, and whether participants had an additional revision phase.

Our findings connect to research on cognitive forcing and human--AI sequencing. Cognitive-forcing designs, including requiring an initial human decision before displaying AI advice, can reduce over-reliance relative to conventional explainable-AI interfaces, although users may perceive these designs as more difficult and prefer them less \cite{Bucinca2021ToTrust}. In a study with veterinary radiologists, requiring provisional judgments before revealing AI inferences reduced agreement with AI regardless of whether the advice was accurate and reduced the perceived usefulness of the AI, without increasing task time \cite{Fogliato2022WhoGoesFirst}. These findings show that sequence meaningfully changes reliance and experience, but do not establish that human-first interaction is always superior.

Research on AI-assisted writing provides a related account of psychological ownership. Greater user influence over AI-generated text has been associated with stronger ownership \cite{Draxler2024AIGhostwriter}, and longer, more detailed prompts can increase ownership by increasing users' contribution and control, although manually written text still produces greater ownership than AI-assisted text \cite{Joshi2025WritingWithAI}. In our study, the ownership mean in AI After was descriptively closer to No AI than the means in AI Before or AI Throughout. This pattern is consistent with the possibility that making an initial contribution supports a stronger connection to the final response, but it does not establish the mechanism or demonstrate equivalence between AI After and No AI.

Nor do the findings support a universal ``human first'' rule. Zhi et al.\ found that early and continuous LLM access improved critical-thinking-task performance when participants had insufficient time, but impaired performance when sufficient time was available \cite{Zhi2026LLMCritical}. That result was obtained in a single document-based essay task, but it demonstrates why workflow sequence should be evaluated in relation to time pressure and task context.

\subsection{Implications for Model Developers}

Continuous AI availability should be treated as an interaction policy rather than a neutral default. Most general-purpose interfaces provide one open-ended interaction space that can support ideation, generation, critique, explanation, or revision. This flexibility is useful, but it leaves users to determine how the AI should participate in each task.

We propose making alternative workflow configurations more explicit. A \textit{Generate} mode could support rapid model-led production. A \textit{Critique} mode could invite an initial human response before identifying weaknesses, counterarguments, or revisions. A \textit{Coach} mode could provide questions, hints, and explanations rather than a completed answer. A \textit{Continuous} mode could retain unrestricted assistance where ongoing collaboration is appropriate. These modes are design proposals motivated by our findings, not configurations directly evaluated beyond the four workflows in our experiment. These design proposals build on prior work showing that cognitive forcing, provocations, and AI-assisted critique can encourage more deliberate engagement with AI-supported tasks \cite{Bucinca2021ToTrust, drosos2025provocations, tian2026critical}.

Interfaces could also retain initial drafts, show changes between human and AI-assisted versions, and allow workers to accept, reject, or revise individual suggestions. Preserving this interaction history is a design implication from our results. More broadly, such functionality aligns with established human--AI interaction guidance emphasizing efficient invocation, dismissal, correction, and user control \cite{amershi2019guidelines}.

Some interfaces may also introduce targeted friction, such as requesting an initial judgment, rationale, or confidence estimate before presenting AI output. In particular, in high risk scenarios such as hiring, performance review, or content moderation, the order in which human judgment and AI assistance are introduced determines accountability and decision quality \cite{novelli2024accountability}. Prior work shows that cognitive-forcing designs can reduce over-reliance, but also that effective interventions may be perceived as more difficult or less desirable \cite{Bucinca2021ToTrust}. Such mechanisms should therefore be configurable and proportionate to the task rather than imposed universally.

Finally, model-level benchmarks do not directly measure whether an interface supports appropriate reliance, cognitive engagement, learning, or psychological ownership. Evaluation should therefore include the complete human--AI workflow and representative users, not only the underlying model.

\subsection{Implications for Organizations Deploying AI}

For organizations, the primary implication is to evaluate AI at the workflow and use-case level rather than treating access to an AI system as the complete deployment decision. The same model may be used as a generator, coach, critic, editor, or continuous collaborator. Deployment reviews should specify when AI enters the workflow, what role it performs, what human contribution precedes or follows it, and which outcomes the workflow is intended to support.

Task characteristics provide a useful basis for selecting configurations to test. Prior work identifies process consequence, social consequence, task familiarity, and task complexity as dimensions that shape workers' preferences for allocating initiative between themselves and AI \cite{he2023rebalancing}. Time pressure, output verifiability, and whether the task is intended to develop expertise may also be relevant. Based on our findings and prior work, organizations could compare:

\begin{itemize}
    \item early or continuous assistance for routine, readily verifiable, or time-constrained work;
    \item coaching or post-attempt assistance for tasks intended to support learning;
    \item a provisional human judgment followed by AI critique for ambiguous or consequential decisions; and
    \item independent ideation followed by AI-supported expansion for creative or strategic work.
\end{itemize}

These are candidate configurations for organizational testing, not universal prescriptions. Our experiment did not establish condition-specific benefits for individual task types, measure durable learning, or study consequential decisions.

Organizations should also assess more than adoption and output quality. Depending on the use case, relevant measures may include completion time, error detection, override and escalation behavior, confidence calibration, cognitive engagement, psychological ownership, delayed comprehension, and diversity across outputs. Similarly, organizations can assess how employees perceive and respond to AI-assisted work produced by their colleagues, including willingness to engage with others' contributions and the extent to which those contributions require substantive revision before use. The importance of measuring outcomes at multiple levels is illustrated by Doshi and Hauser's short-story experiment: access to generative AI improved evaluations of individual stories while making stories more similar to one another \cite{doshi2024generative}. Whether an equivalent pattern occurs in organizational tasks remains an empirical question.

Employees should also participate in workflow selection, pilot evaluation, and post-deployment review. Worker-voice research recommends involving employees during problem definition, co-design of technology and work processes, training, and implementation because workers possess situated knowledge about how technologies affect their work \cite{kochan2024bringing}. Training should therefore extend beyond prompt construction to include selecting an appropriate workflow, verifying AI output, recognizing tasks that require independent judgment, and escalating uncertainty.

In consequential settings, the presence of a human reviewer should not be treated as evidence that oversight is effective. Green and Chen found that participants using algorithmic risk assessments could remain poorly calibrated and exhibit biased interactions with model advice \cite{green2019principles}. Organizations should evaluate whether workers can identify errors, understand the limits of the system, exercise authority to override it, and do so under realistic time and incentive structures.

\section{Limitations and Future Work}

This study has several limitations. First, participants constituted an AI-engaged convenience sample from a single large e-commerce organization, with Engineering representing the largest group. Study 2 participants also self-selected from Study 1, and sharing AI conversations was voluntary. The findings may therefore not generalize to less AI-experienced employees, non-technical roles, smaller organizations, or other industries. Analyses of shared conversations may also overrepresent participants who were more comfortable disclosing their AI use.

Second, the experiment used three standardized workplace-relevant scenarios rather than participants' own consequential work. This improved comparability across conditions but limited ecological validity and did not capture variation in task familiarity, error severity, personal relevance, or the relationship between the worker and the recipient. The four conditions also differed in phase structure, revision opportunities, and likely AI exposure in addition to access sequence. We therefore interpret the findings as effects of the tested workflow configurations rather than timing alone. Because the study used a single model and interface, the results may also differ across AI systems and interaction designs.

Third, our measures capture immediate rather than durable outcomes. Cognitive engagement was self-reported, immediate task-specific comprehension does not establish long-term learning, and evaluator-rated quality does not capture every dimension of workplace success.

Future research should use factorial designs to separate access sequence, AI exposure, revision opportunities, and time pressure. Replications should include non-technical roles, multiple organizational contexts, and self-selected or consequential work, while combining self-reports with behavioral data. Longitudinal studies are needed to examine effects on independent performance, durable learning, professional judgment, and psychological ownership, including whether workflows that optimize near-term output conflict with workers' longer-term capability and agency. Research should also extend beyond individual tasks to team-level outcomes such as solution diversity, knowledge distribution, and correlated errors, particularly as agentic systems assume greater planning and execution authority.

\section{Conclusion}
Across an organizational survey and randomized experiment, we find that
AI workflow configuration shapes work outcomes in different directions.
Continuous AI access reduced perceived task difficulty but was associated with lower self-reported cognitive engagement and psychological ownership than No AI. Task satisfaction, immediate task-specific comprehension, and overall completion time did not differ reliably across configurations. These findings do not establish a universally optimal sequence. Rather, they position when and how AI enters a task as a workflow-design choice that should be evaluated against the particular performance and worker outcomes an organization seeks to support.

\bibliographystyle{ACM-Reference-Format}
\bibliography{yourbibfile}

\clearpage

\onecolumn
\appendix
\section{Appendix A: Additional Details for Study 1}

\begin{figure}[H]
  \centering
  \includegraphics[width=0.95\textwidth]{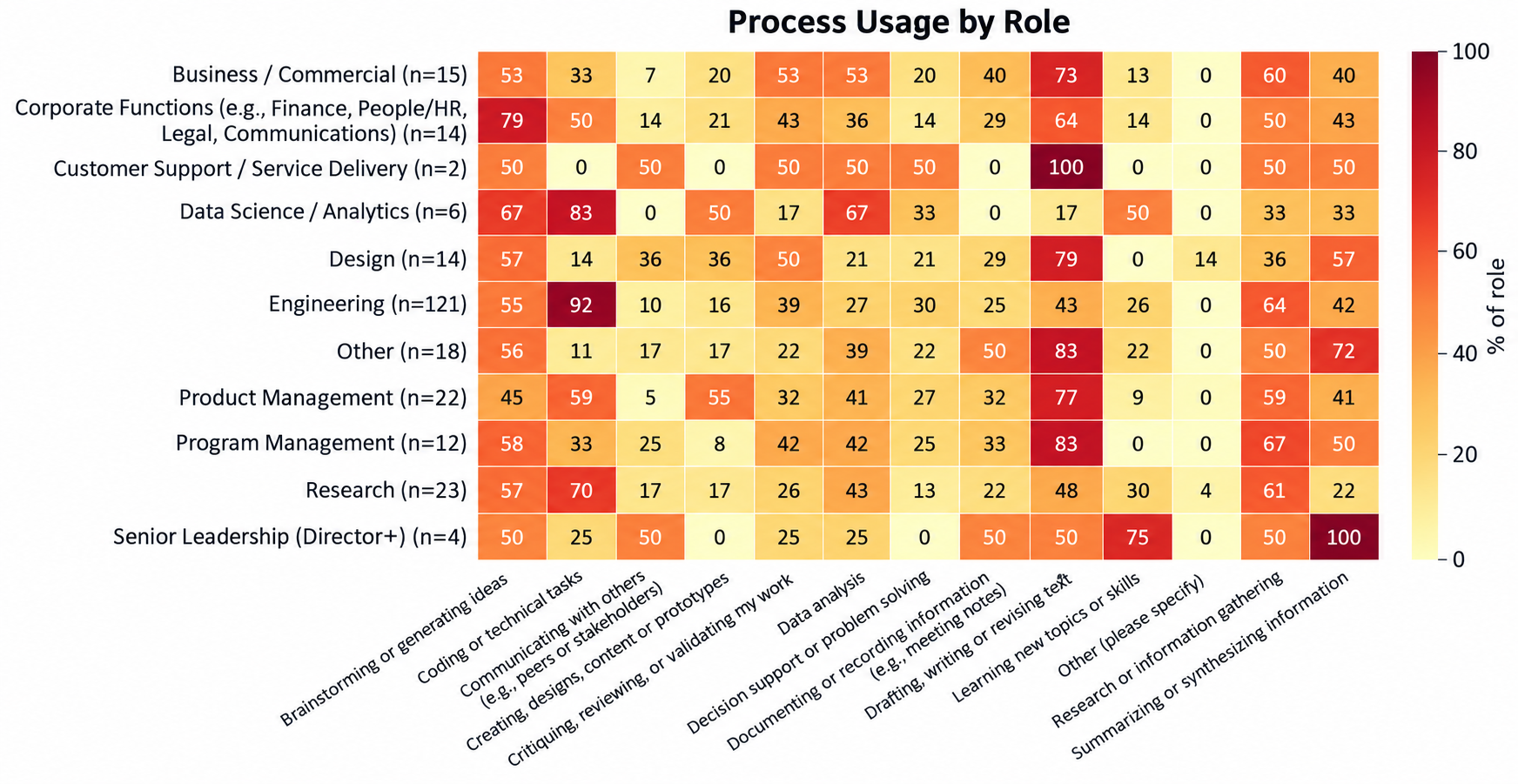}
  \caption{Knowledge workers' AI use across tasks.}
  \label{fig:employee-use}
\end{figure}

\begin{figure}[H]
  \centering
  \includegraphics[width=0.7\textwidth]{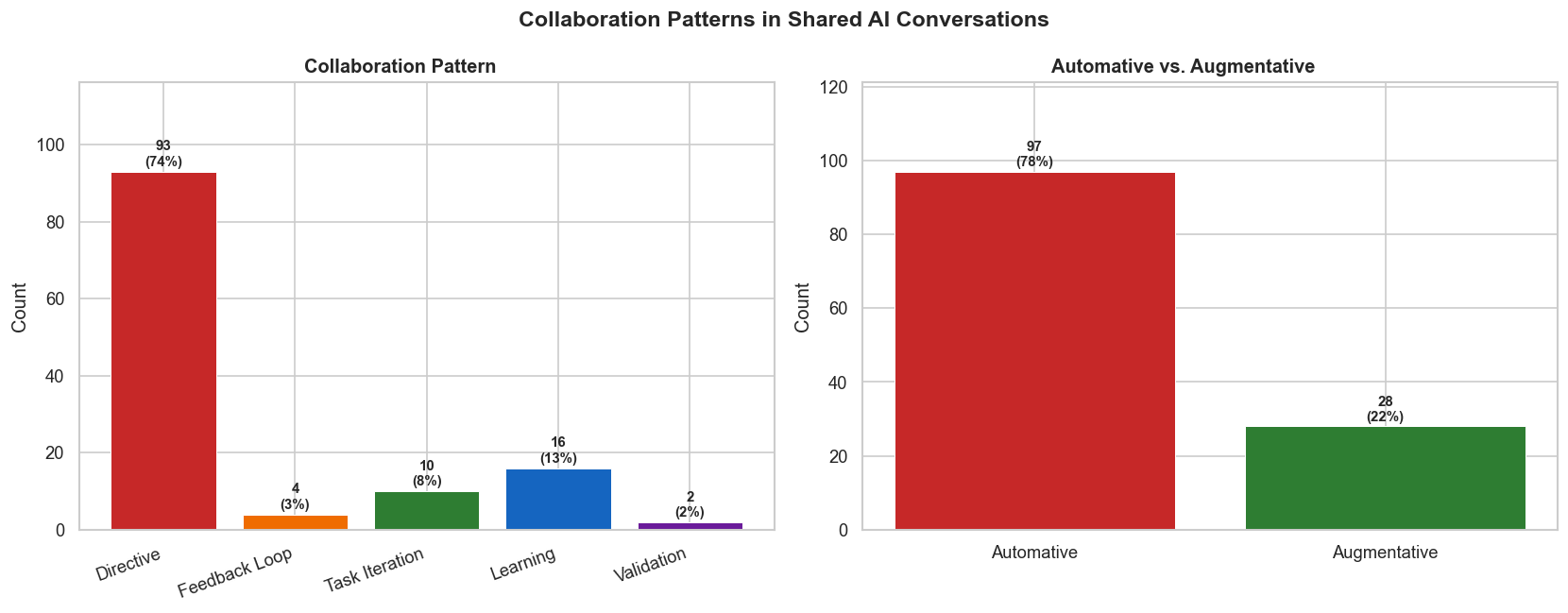}
  \caption{Collaboration patterns in the AI conversations and prompts participants shared ($n=125$), coded using the taxonomy of \cite{Handa2025WhichEconomic}. Left: distribution across the five patterns. Right: the same data grouped into automative (Directive, Feedback Loop) versus augmentative (Task Iteration, Learning, Validation) behaviors.}
  \label{fig:collabpatternsurvey1}
\end{figure}

\begin{figure}[H]
  \centering
  \includegraphics[width=0.7\textwidth]{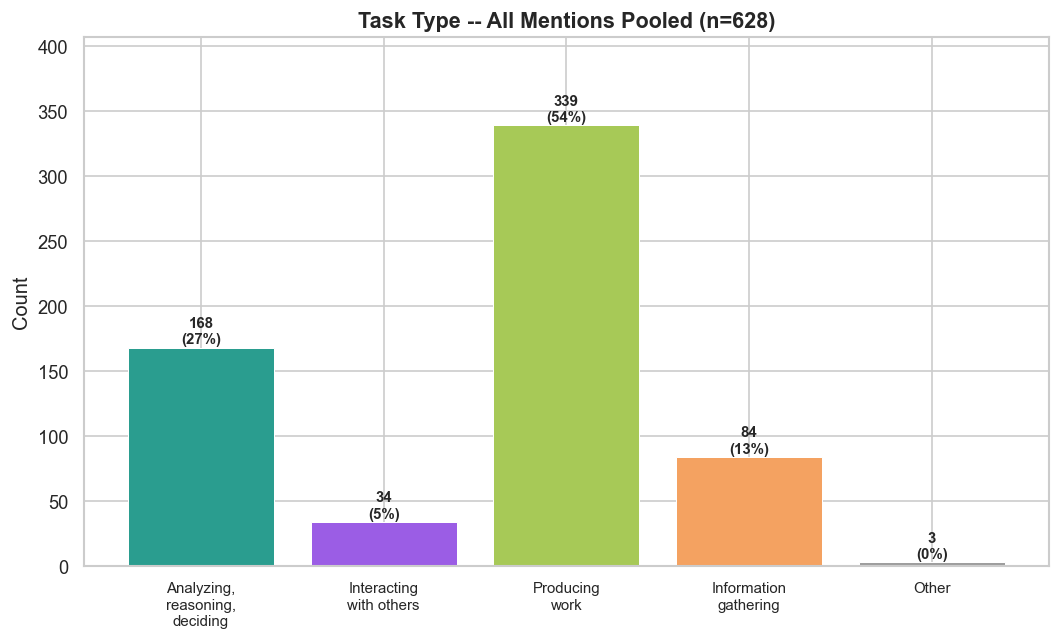}
  \caption{Distribution of task types across all 626 tasks participants reported using AI for, classified using the taxonomy of \cite{Microsoft2026AgentsHumanAgency}. Each respondent could contribute up to three tasks. ``Producing work'' accounts for over half of all reported tasks.}
  \label{fig:collabpatternsurvey2}
\end{figure}

\section{Appendix B: Task Classification Judge Instructions}
\label{app:task_classification_judge}

\begin{tcolorbox}[
    colback=gray!10,
    colframe=gray!50,
    boxrule=1pt,
    arc=4pt,
    left=5pt,
    right=5pt,
    top=8pt,
    bottom=8pt,
    fontupper=\ttfamily\footnotesize,
    width=\textwidth
]

CATEGORY\_DEFINITIONS = """\

Analyzing, reasoning, and deciding - working through problems, weighing options, and making judgments; includes making decisions \& solving problems, analyzing data or information, thinking creatively, processing information, judging the qualities of objects or services, and evaluating compliance.

Interacting with others - communicating or exchanging information with people; includes communicating with supervisors or peers and interpreting information for others.

Producing work - generating tangible outputs or artifacts; includes documenting or recording information and working with computers.

Information gathering - searching for, collecting, or retrieving information; primarily getting information.

Other - does not clearly fit any of the above categories.

"""

SYSTEM\_PROMPT = f"""

You are an expert qualitative research assistant acting as a judge. You will be given a short, free-text survey response describing a task someone used an AI assistant for. Classify the response into exactly ONE of the following 5 categories, choosing the single best fit even when a response could plausibly touch more than one category. Only use ``Other'' when the response truly does not fit any of the first 4 categories:

\end{tcolorbox}

\section{Appendix C: Additional Details for Study 2}

\begin{figure}[H]
  \centering
  \includegraphics[width=0.7\textwidth]{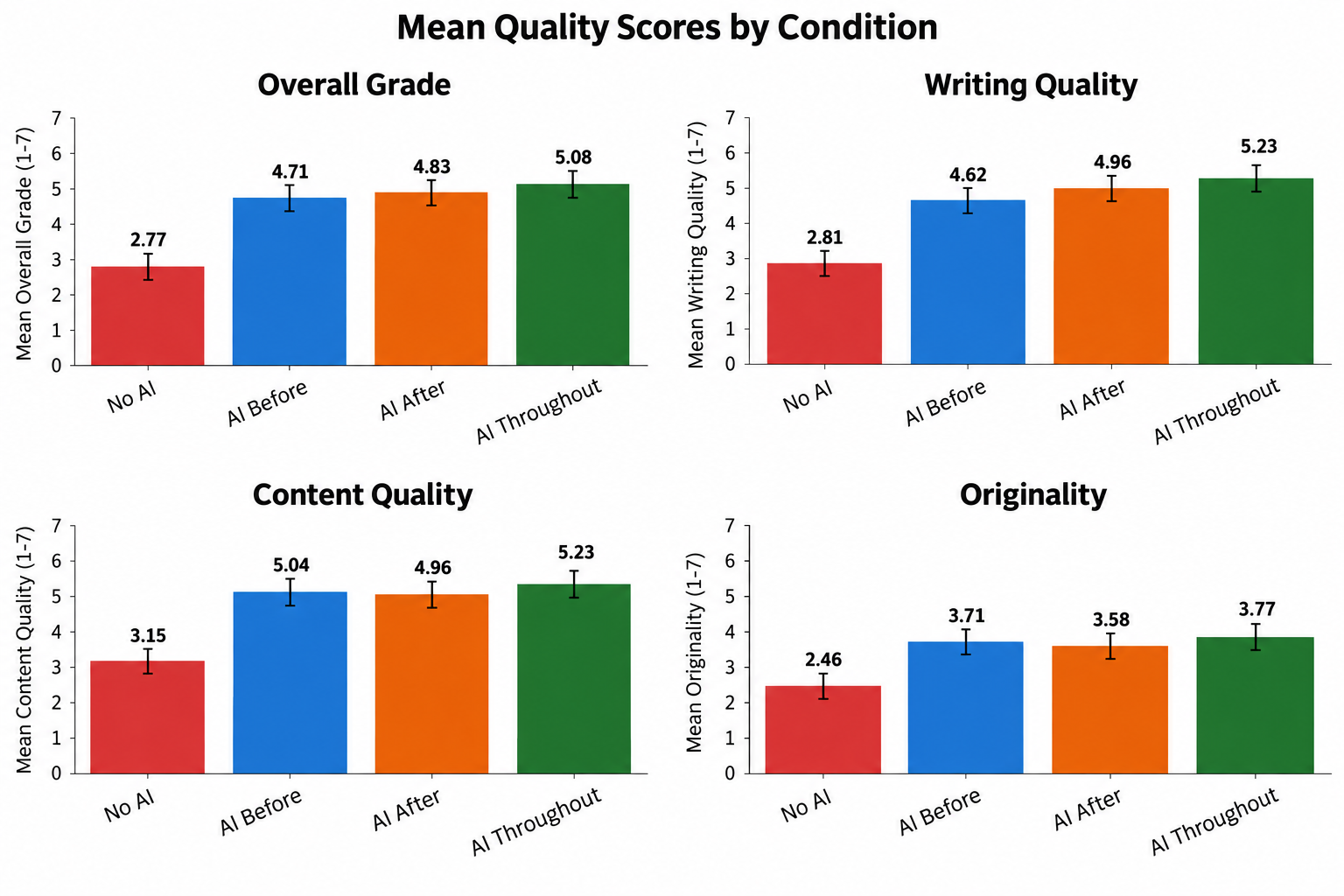}
  \caption{LLM judge scoring output quality.}
  \label{fig:plot-grades}
\end{figure}

\begin{figure}[H]
  \centering
  \includegraphics[width=0.7\textwidth]{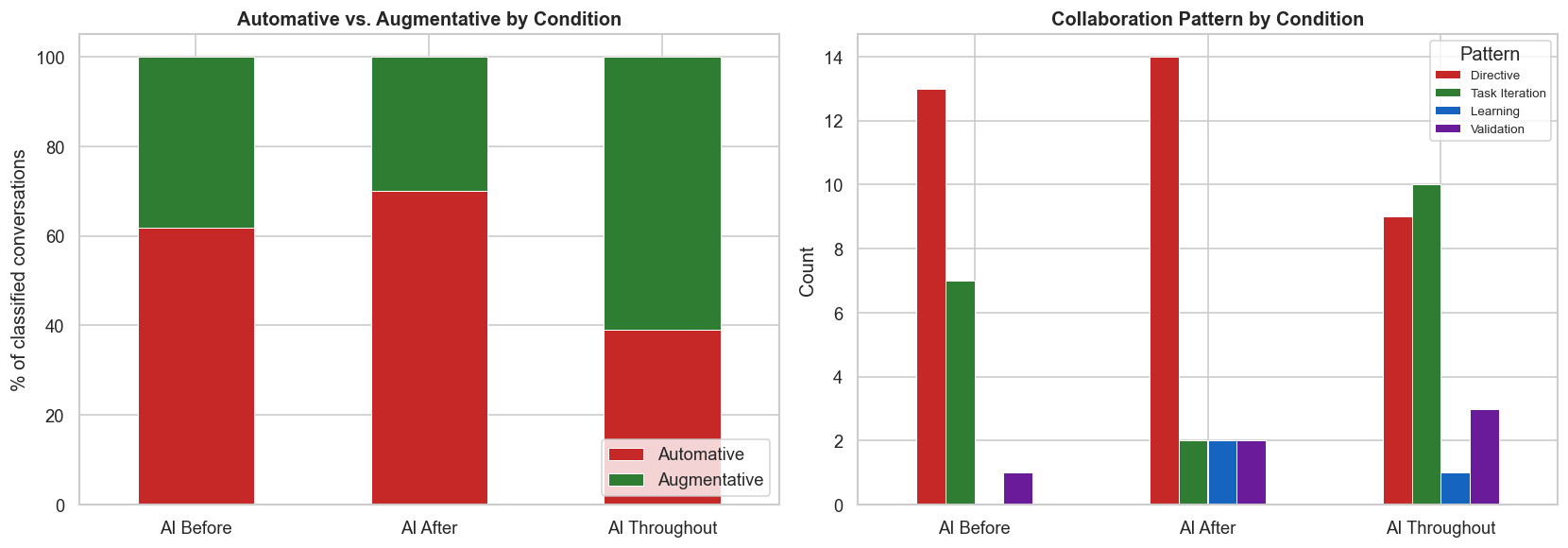}
  \caption{Collaboration patterns by AI-timing condition ($n=64$ coded conversations).
Left: proportion of automative versus augmentative interactions within each condition.
Right: counts for each individual pattern. The augmentative share was highest in AI
Throughout (61\%) and lowest in AI After (30\%), but this difference was not
statistically significant, $\chi^2(2)=4.55$, $p=.103$.}
  \label{fig:collab-condition}
\end{figure}

\begin{figure}[H]
  \centering
  \includegraphics[width=0.7\textwidth]{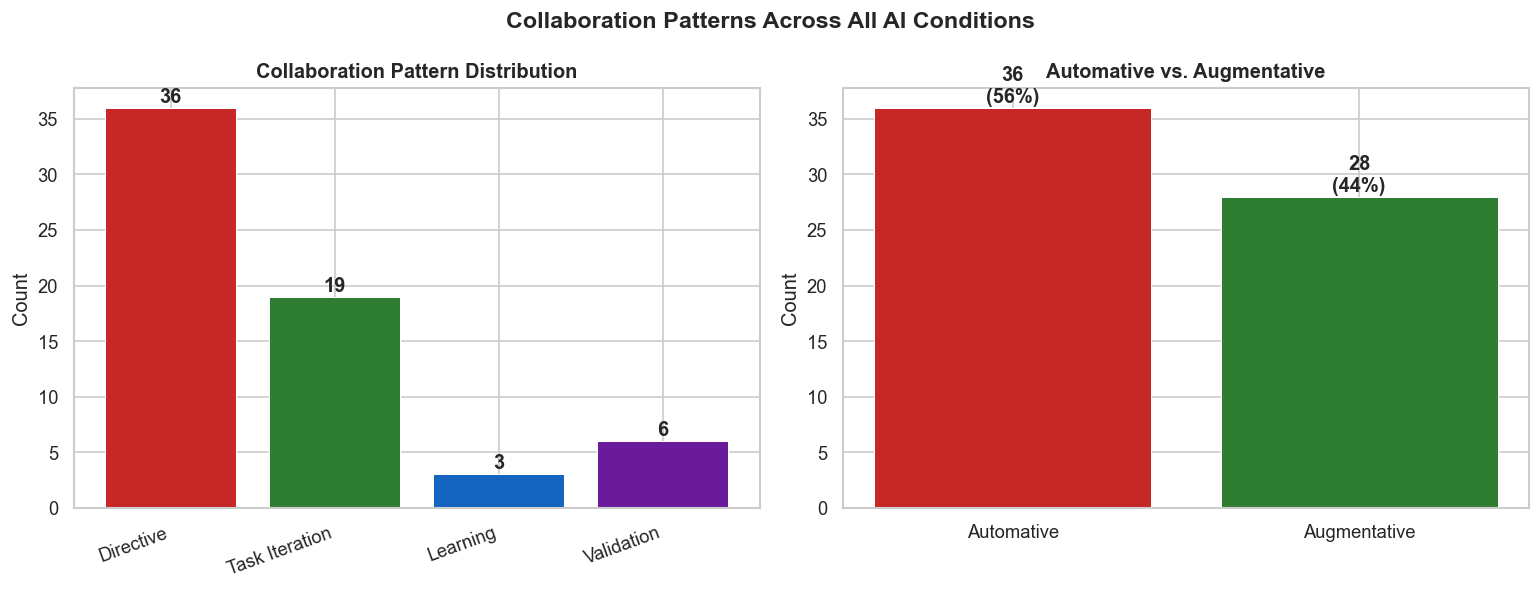}
  \caption{Collaboration patterns pooled across the three AI conditions ($n=64$),
coded using the taxonomy of \cite{Handa2025WhichEconomic}. Left: distribution
across individual patterns. Right: the same data grouped into automative (Directive,
Feedback Loop) and augmentative (Task Iteration, Learning, Validation) behaviors.
Directive was the single most common pattern (36, 56\%), and automative and
augmentative interactions were close to evenly split (56\% vs.\ 44\%). Feedback Loop
did not occur in any conversation and is therefore absent from the left panel.}
  \label{fig:collab-overall}
\end{figure}

\begin{figure}[H]
  \centering
  \includegraphics[width=0.4\textwidth]{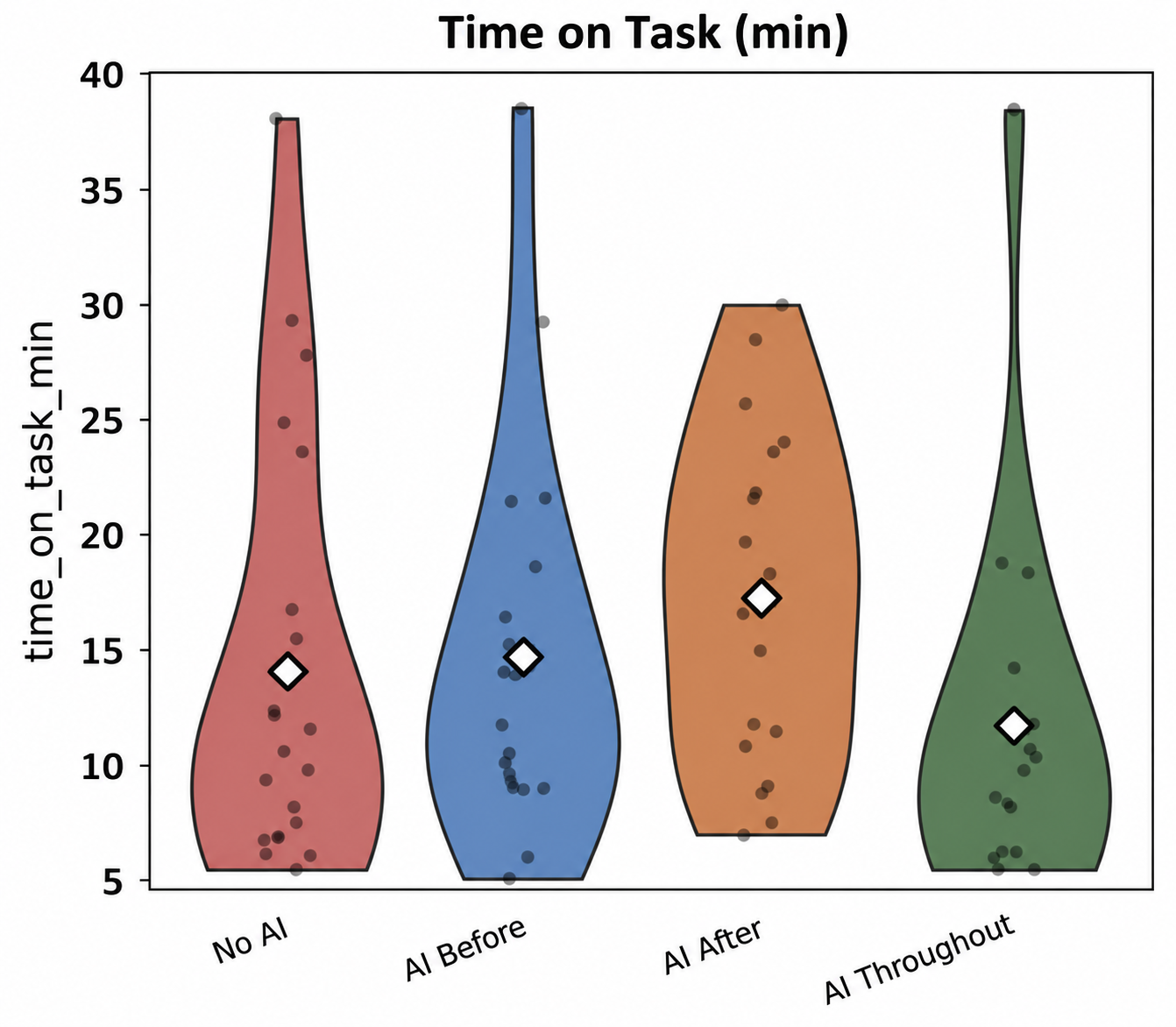}
  \caption{Effect of AI on timing.}
  \label{fig:timing}
\end{figure}

\begin{figure}[H]
  \centering
  \includegraphics[width=0.7\textwidth]{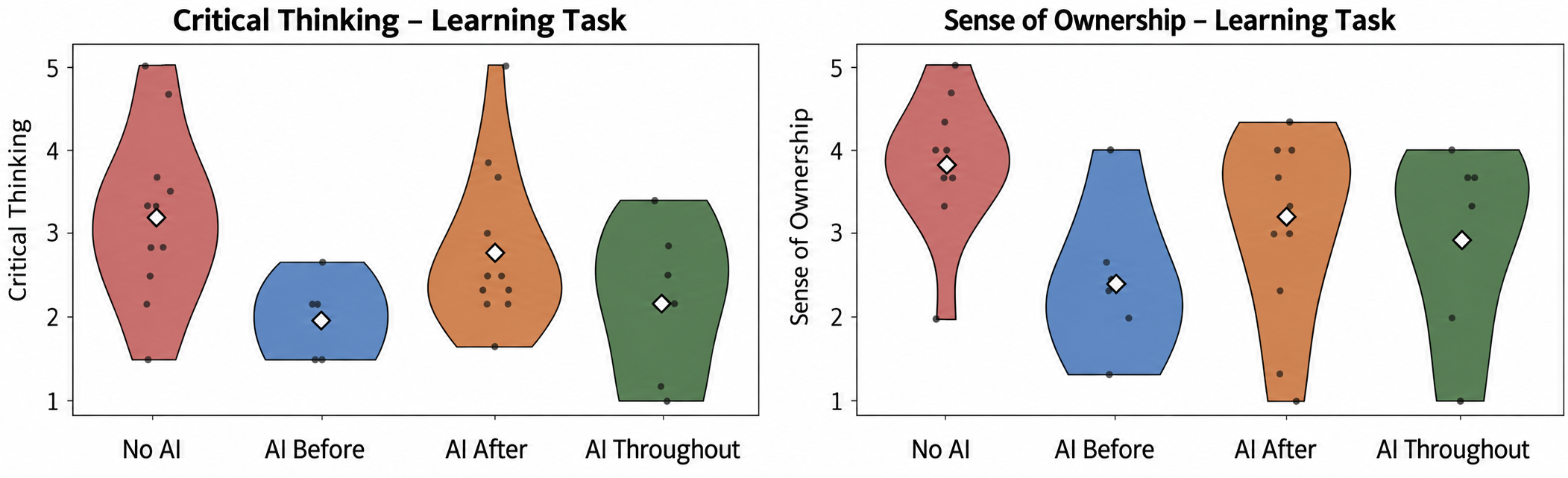}
  \caption{Outcomes related to learning.}
  \label{fig:plot-taskai2}
\end{figure}

\begin{figure}[H]
  \centering
  \includegraphics[width=0.6\textwidth]{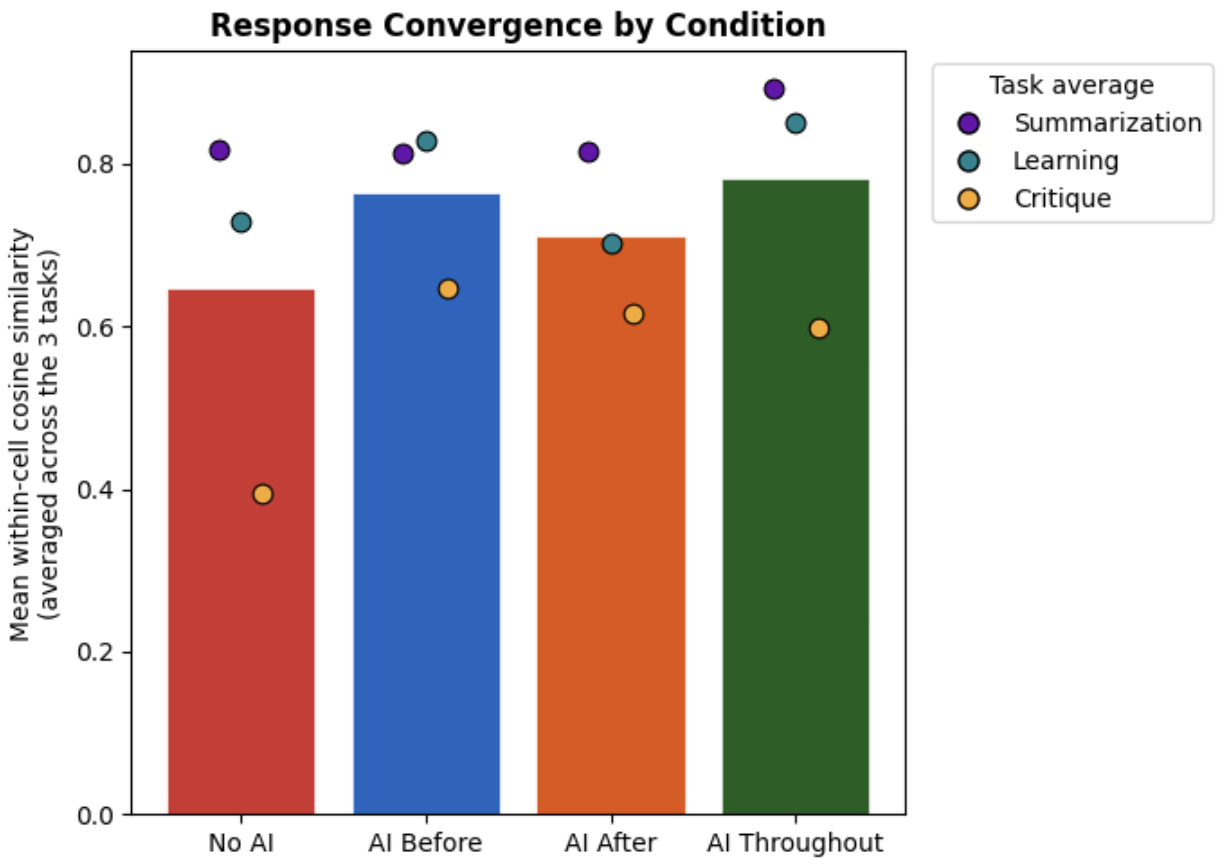}
  \caption{Condition × Homogenization effects. Bars show mean within-condition cosine similarity (higher = greater response convergence, lower = greater diversity). Dots represent task-specific averages (Summarization, Learning, Critique)}
  \label{fig:homogenize}
\end{figure}

% Add this to your preamble if not already included:
% \usepackage{tcolorbox}
% \usepackage{xcolor}

\section{Appendix D: Instructions for Output Quality}
\label{app:llm_judge}

\subsection{Human Reviewer Instructions}
For each response, the evaluator received the complete task instructions, the corresponding source material, a task-specific checklist of required content, and the participant's final response. Experimental condition labels were withheld. Responses were rated on overall quality using task-specific requirements and a general rubric from Noy and Zhang (2023) \cite{noy2023experimental}. Human raters, blinded to condition, independently scored a stratified sample covering each task-by-condition cell.

\begin{tcolorbox}[
    colback=gray!10,
    colframe=gray!50,
    boxrule=1pt,
    arc=4pt,
    left=5pt,
    right=5pt,
    top=8pt,
    bottom=8pt,
    fontupper=\ttfamily\footnotesize,
    width=\textwidth
]

\textbf{Human Rater Instructions:}

\textbf{Instructions for coding (based on Noy \& Zhang)}

For each response, you will first provide an overall grade based on the quality of the response in a real-life work setting.

You will be asked to grade on the following criteria:

\textbf{EVALUATION CRITERIA}
 
\textit{WRITING QUALITY}
\begin{itemize}
    \item Is the text well-structured and easy to follow?
    \item Are paragraphs and sentences logically organized?
    \item Is the language clear and easy to understand?
    \item Are technical terms and jargon explained or avoided?
    \item Is the text free of errors in grammar, punctuation, and spelling?
\end{itemize}
 
\textit{CONTENT QUALITY}
\begin{itemize}
    \item Does the text effectively answer the prompt provided?
    \item Is the information accurate and comprehensive?
    \item Would the intended audience be receptive to the text?
    \item Is the text engaging?
\end{itemize}
 
\textit{ORIGINALITY}
\begin{itemize}
    \item Are the ideas presented original and creative?
\end{itemize}
 
---
 
\textbf{INSTRUCTIONS FOR OVERALL SCORE (1-7)}
 
1-2 (Poor): Response fails basic standards. Inaccurate, unclear, poorly written, or does not address the prompt.
 
3-4 (Below Average to Average): Response adequately addresses prompt but has notable weaknesses in writing quality, content, or originality. Requires revisions.
 
5-6 (Above Average to Good): Response is well-executed across most criteria. Clear writing and accurate information, though may lack originality or depth.
 
7 (Excellent): Response exemplifies high quality across all criteria. Well-written, comprehensive, original, and immediately useful in real-world setting.

---

\textbf{TASKS THAT WERE USED IN THE EXPERIMENT FOR REFERENCE}

See Appendix ~\ref{app:tasks}
 
\end{tcolorbox}

\subsection{Judge Instructions}

\begin{tcolorbox}[
    colback=gray!10,
    colframe=gray!50,
    boxrule=1pt,
    arc=4pt,
    left=5pt,
    right=5pt,
    top=8pt,
    bottom=8pt,
    fontupper=\ttfamily\footnotesize,
    width=\textwidth
]

\textbf{LLM Judge Prompt:}

\textbf{DATA COLUMNS}
 
\textit{Input columns you will receive:}
\begin{itemize}
    \item Experiment ID: ID tracker for this response
    \item Task: Which task this response addresses (1, 2, or 3)
    \item final\_output: The response content to evaluate for quality
\end{itemize}
 
\textit{Output columns you should provide:}
\begin{itemize}
    \item Experiment ID: [Copy from input]
    \item Task: [Copy from input]
    \item overall\_grade: [1-7]
    \item writing\_quality: [1-7]
    \item content\_quality: [1-7]
    \item originality: [1-7]
    \item justification: [Brief explanation of scores]
\end{itemize}
 
---
 
\textbf{EVALUATION CRITERIA}
 
\textit{WRITING QUALITY}
\begin{itemize}
    \item Is the text well-structured and easy to follow?
    \item Are paragraphs and sentences logically organized?
    \item Is the language clear and easy to understand?
    \item Are technical terms and jargon explained or avoided?
    \item Is the text free of errors in grammar, punctuation, and spelling?
\end{itemize}
 
\textit{CONTENT QUALITY}
\begin{itemize}
    \item Does the text effectively answer the prompt provided?
    \item Is the information accurate and comprehensive?
    \item Would the intended audience be receptive to the text?
    \item Is the text engaging?
\end{itemize}
 
\textit{ORIGINALITY}
\begin{itemize}
    \item Are the ideas presented original and creative?
\end{itemize}
 
---
 
\textbf{OVERALL SCORE SCALE (1-7)}
 
1-2 (Poor): Response fails basic standards. Inaccurate, unclear, poorly written, or does not address the prompt.
 
3-4 (Below Average to Average): Response adequately addresses prompt but has notable weaknesses in writing quality, content, or originality. Requires revisions.
 
5-6 (Above Average to Good): Response is well-executed across most criteria. Clear writing and accurate information, though may lack originality or depth.
 
7 (Excellent): Response exemplifies high quality across all criteria. Well-written, comprehensive, original, and immediately useful in real-world setting.
 
\end{tcolorbox}
 
\newpage
 
\section{Appendix E: Tasks Description}
\label{app:tasks}
 
\begin{tcolorbox}[
    colback=blue!5,
    colframe=blue!40,
    boxrule=1pt,
    arc=4pt,
    left=10pt,
    right=10pt,
    top=10pt,
    bottom=10pt,
    fontupper=\ttfamily\small
]
 
\textbf{TASK 1: SUMMARIZATION}
 
\textit{Scenario:} Manager requests concise summary of UX research report for leadership meeting. Initiative goal: increase seller adoption of AI-powered tools by 10\% over next year.
 
\textit{Task:} Prepare executive summary (1-2 paragraphs) including:
\begin{itemize}
    \item Primary objective of the research
    \item Three key findings for leadership
    \item Most important customer pain point
    \item Two recommendations/opportunities
    \item One or two remaining questions to investigate
\end{itemize}
 
---
 
\textbf{TASK 2: LEARNING A NEW SKILL}
 
\textit{Scenario:} Team developed new AI-powered feature. Goal: successfully submit AI Intake request and avoid delays. Manager asks to learn AI Intake process first.
 
\textit{Task:} Prepare brief (1-2 paragraphs) including:
\begin{itemize}
    \item Purpose of AI Intake process; key information and documentation required
    \item Most important steps for successful submission
    \item One or two clarifying questions before beginning submission
\end{itemize}
 
---
 
\textbf{TASK 3: CRITIQUING/REVIEWING}
 
\textit{Scenario:} Colleague drafted status update email to Directors+ about a live video tagging product. Initiative goal: increase viewer-to-purchase conversion by 20\% within 90 days of launch. Manager asks for review before sending.
 
\textit{Task:} Prepare short critique (1-2 paragraphs) including:
\begin{itemize}
    \item Most important error or weakness
    \item At least one other thing to fix or add
    \item One broader recommendation to improve email
    \item One question to ask colleague before approving
\end{itemize}
 
\end{tcolorbox}

\end{document}